\documentclass[preprint,12pt]{elsarticle}
\usepackage{amsmath,amssymb,graphicx,booktabs,multirow,bm,array,longtable}
\usepackage{caption}
\usepackage{lmodern}
\usepackage[hidelinks]{hyperref}

\newcolumntype{P}[1]{p{#1}<{\raggedright}}
\journal{arXiv}
\begin{document}
\begin{frontmatter}
\title{Sampling a prescribed altitude shell with a maintenance-free low lunar orbit: inclination, insertion phase and coverage limits}
\author[tku]{Fu-Yuen Hsiao\corref{cor1}}\ead{fyhsiao@mail.tku.edu.tw}
\author[tku]{Kaiti Wang}
\author[tku]{Wei-Cheng Chou}
\cortext[cor1]{Corresponding author}
\address[tku]{Department of Aerospace Engineering, Tamkang University, New Taipei City 251301, Taiwan}
\begin{abstract}
This paper proposes a method for designing eccentric low lunar orbits that sample a prescribed altitude shell over a multi-year mission without orbit maintenance. Most lunar missions today use frozen, near-circular orbits for safety and fuel efficiency. Some future missions, however, may need to sample a range of altitudes across many latitudes and longitudes, for example to profile the near-Moon plasma, crustal magnetic fields or the gravity field. For them, a circulating eccentric orbit is better suited. Such orbits are currently designed by propagation search, which is time-consuming and cannot cover the whole design space. We pose the requirement as a coverage problem: the orbit must cross every latitude--altitude cell of the shell while staying above a safety floor. Using a doubly averaged theory, we show that the inclination controls this coverage through the frozen center of the slow dynamics, and that this center reaches the origin on a zero line. A second-order correction shows that the tesseral harmonics move this line by $1.3^\circ$--$1.5^\circ$ to a lower inclination. These results yield a design chart, a circulation condition and a prediction of the coverage and the lowest altitude. The prediction agrees with full-force simulations within one cell and 3~km for the six orbits of a locked prediction test. Hemispheric symmetry, longitude coverage and perilune margin cannot all be maximized together. The method replaces most of the propagation search in preliminary design, states the trade-off for mission planners sampling any chosen altitude shell, and supports future lunar science missions.
\end{abstract}
\end{frontmatter}

\section{Introduction}
\label{sec:intro}
\subsection{Motivation}
This work is motivated by a notional 2043 lunar science mission supported by the Taiwan Space Agency (TASA) \cite{2025TASAmid2}, which will measure lunar whistler waves at different altitudes; the science background is described in a previous study \cite{Hsiao2026mech}. Sampling several altitudes helps to separate the wave sources from their attenuation in the lunar ionosphere \cite{2025Wang,WangChang2023}. The science requirement is to sample the latitudes between $20^\circ$ and $70^\circ$ in both hemispheres, at $5^\circ$ intervals, at altitudes spread over 50--200~km and at all longitudes. To save propellant, an orbit that needs no routine maintenance is preferred. The orbit in the project report \cite{2026TASAmid4}, $60\times200$~km at $80.5^\circ$, does not meet this requirement in full. Although inspired by this sampling mission, the method developed here is formulated for general specifications of the altitude range, the latitudes and the longitude coverage. The test cases use the epoch of the project report, which fixes the geometry of the Earth perturbation and the preferred insertion phase.

\subsection{Literature review}
Low lunar orbits are usually either kept near-circular by regular maneuvers or placed on frozen orbits. A frozen orbit has no long-period variation in its eccentricity and argument of periapsis. Frozen orbits have long been used in Earth-orbit design \cite{Cutting1978}, and lunar frozen orbits have been studied extensively \cite{ElipeLara2003,ElyLieb2005,FoltaQuinn2006,Abad2009,NieGurfil2018}. Both approaches fix the altitude at which each latitude is crossed. Eccentric orbits whose periapsis circulates have been studied as long-lived science orbits around planetary moons \cite{RussellBrinckerhoff2009}. At the Moon, McArdle and Russell \cite{McArdleRussell2021} computed circulating eccentric periodic orbits at altitudes where the Earth drives the apsidal motion. For low lunar orbits, the long-term evolution of the eccentricity requires the zonal series to about degree~50 \cite{SanJuan2020}. The monthly forced eccentricity caused by the odd-degree tesseral harmonics has been obtained in closed form and used for station keeping \cite{Yarndley2025,Yarndley2026}. Lara \cite{Lara2025} studied the coupling of the tesseral harmonics with the lunar rotation using a Lie-transform theory. He showed that this coupling appears at second order and is amplified by the ratio of the orbital rate to the rotation rate. The coupling moves the frozen orbits away from the $\bar\omega=\pm90^\circ$ of zonal models, in a field truncated at degree and order~3 and for near-circular orbits about 50~km above the surface. In practice, long-lived low lunar orbits are often found numerically. Bosanac and Miceli \cite{Bosanac2026}, for example, propagated coarsely sampled initial conditions for 180~days in a $100\times100$ lunar gravity field with the Earth and the Sun, and used trajectory clustering to isolate the long-lifetime orbits. The orbit of the project report \cite{2026TASAmid4} was likewise found by trial and error with full-force propagation.

\subsection{Research gaps, approach and contributions}
A previous study of this test orbit \cite{Hsiao2026mech} explained its perilune margin and its marginal circulation without maintenance. Compared with this study and the literature reviewed above, four gaps remain for the design:
\begin{enumerate}
\item Frozen orbits fix the crossing altitudes, and the studies of circulating orbits do not address the coverage of a prescribed altitude shell. No criterion for such coverage exists.
\item Whether a candidate orbit covers a shell can be checked only by propagating it. The search is time-consuming, samples the design space coarsely, and must be repeated for every new shell or safety floor.
\item The second-order tesseral coupling is known to move the frozen orbits \cite{Lara2025}. Its effect on the design inclination and on the coverage has not been determined for a full degree-50 field and eccentric orbits.
\item How the hemispheric balance depends on the inclination and the altitude, and what covering all longitudes costs in perilune margin, have not been quantified.
\end{enumerate}
We formulate the requirement as a coverage problem: find the orbit that crosses the most latitude--altitude cells of a prescribed shell above a safety floor $h_f$. The problem is treated in two stages, first in latitude and altitude and then with the longitude added. We combine a doubly averaged theory with full-force propagation in the General Mission Analysis Tool (GMAT), which is used only for verification.

The contributions are:
\begin{enumerate}
\item We propose the first coverage formulation of the altitude-sampling requirement and give maps of the best achievable coverage for given shell altitudes and safety floor. The maps let the shell be chosen before the orbit is designed.
\item We derive the first-order slow dynamics in closed form over inclination and altitude, and find that the frozen center reaches the origin on a zero line set by the odd zonal terms. This line fixes the design inclination.
\item We derive, for the first time, a second-order center correction for a full degree-50 field and eccentric orbits, and quantify how far the tesseral harmonics lower the zero line. From it we derive a circulation condition and a prediction of the coverage and the lowest altitude, which agree with full-force simulations.
\item We find that the order-1 tesseral harmonics keep the orbit lower on the near side, and derive a necessary condition for covering all longitudes, the first such condition for low lunar orbits.
\item We quantify the trade-offs of the design. The achievable coverage depends on the choice of the shell and the safety floor, and hemispheric symmetry, longitude coverage and perilune margin cannot all be maximized together.
\item We propose a design procedure, based on a design chart, that replaces most of the propagation search in preliminary design. It can be used in future missions with similar sampling requirements.
\end{enumerate}

\subsection{Outline}
Section~\ref{sec:problem} states the design problem. Section~\ref{sec:pred} develops the theory: the frozen center and the hemispheric balance, the closed-form slow dynamics, the screening estimates and the second-order prediction of circulation, coverage and lowest altitude. Section~\ref{sec:method} describes the coverage evaluation and the design set used to test it. Section~\ref{sec:incl} shows with the model how the inclination controls the coverage, Section~\ref{sec:map} gives the coverage maps, and Section~\ref{sec:verify} the recommended design and its full-force verification. Section~\ref{sec:valid} tests the prediction against propagation, including a blind test, Section~\ref{sec:lon} adds the longitude and the resulting trade-off, Section~\ref{sec:discussion} discusses the limits of the method, and Section~\ref{sec:concl} concludes. The supplementary material gives the nomenclature, the initial states and further derivations and tables.

\section{Design problem}
\label{sec:problem}
\subsection{Cells and coverage}
\label{sec:cells}
The requirement is stated on a latitude belt $\varphi_{\min}\le|\varphi|\le\varphi_{\max}$ in both hemispheres and an altitude shell $[h_1,h_2]$. The altitude, denoted by $h$, is measured above a sphere of lunar radius. The lunar radius, however, takes different values in different uses. In this paper, $R_M=1738.0$~km, the reference radius of the LP165P \cite{Konopliv2001} and GRGM1200A \cite{Goossens2016} gravity fields, is used in the orbit propagation. GMAT \cite{GMAT} measures its altitude output above its default lunar equatorial radius of 1738.2~km with zero flattening; we adopt $R_{\rm alt}=1738.2$~km for all \emph{presented} altitudes, so that they compare directly with that output, as in the previous study \cite{Hsiao2026mech}. The \emph{presented} altitude values are therefore 0.2~km smaller than the design values, but each, added to its own reference radius, gives the same radius, $r=h+R_M=h_{\rm alt}+R_{\rm alt}$, where $h_{\rm alt}$ denotes a presented altitude. For example, a $60\times200$~km orbit has the design perilune and apolune radii of 1798~km and 1938~km. These radii define the initial semimajor axis and eccentricity used in the derivation below and in the GMAT propagation; the corresponding apsis altitudes, as GMAT reports them and as they are presented in this paper, are 59.8~km and 199.8~km. Mean altitudes, apsides and orbit designations such as $60\times200$~km are design altitudes; the lowest and crossing altitudes obtained from the model or GMAT, and the altitudes in the tables and figures, are \emph{presented} altitudes; altitude differences, such as margins and offsets, do not depend on the reference.

The belt is sampled at latitudes spaced by $\Delta\varphi$, and the shell is divided into altitude bins of width $\Delta h$. A cell is one sampled latitude in one hemisphere combined with one altitude bin, so that the shell contains
\begin{equation}
N_c=2\left(\frac{\varphi_{\max}-\varphi_{\min}}{\Delta\varphi}+1\right)\frac{h_2-h_1}{\Delta h}
\label{eq:nc}
\end{equation}
cells. A cell is covered if the spacecraft crosses that latitude, in either direction, at an altitude in that bin at least once during the mission. The coverage is the fraction of covered cells,
\begin{equation}
C(h_1,h_2)=\frac{N_{\rm cov}}{N_c},
\label{eq:cov}
\end{equation}
where $N_{\rm cov}$ is the number of cells crossed at least once. For coverage at all longitudes, each cell is split further into longitude bins of width $\Delta\lambda$. A cell in latitude, altitude and longitude can be covered only if its latitude--altitude cell is, so full coverage in the latitude--altitude plane is a necessary condition for full coverage at all longitudes. We therefore treat the latitude--altitude cells first and add the longitude afterwards. The test cases use the mission values $\varphi_{\min}=20^\circ$, $\varphi_{\max}=70^\circ$, $\Delta\varphi=5^\circ$, $\Delta h=10$~km and $\Delta\lambda=10^\circ$, for which the 50--200~km shell has 330 latitude--altitude cells.

\subsection{Coordinate systems}
\label{sec:frames}
\begin{figure}[htbp]
\centering
\includegraphics{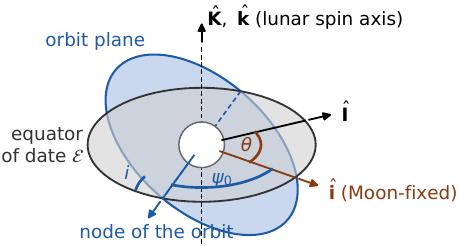}
\caption{Coordinate systems and angles. All parameters are defined in Section~\ref{sec:problem}. The figure is not drawn to scale.}
\label{fig:frames}
\end{figure}

Two coordinate systems are used. The lunar equator of date $\mathcal E$ is a quasi-inertial system with the unit vectors $\hat{\mathbf I}$, $\hat{\mathbf J}$, $\hat{\mathbf K}$: $\hat{\mathbf K}$ is the lunar spin axis of date, $\hat{\mathbf I}$ points to the ascending node of the equator of date on the J2000 lunar equator, and $\hat{\mathbf J}=\hat{\mathbf K}\times\hat{\mathbf I}$. Its axes do not rotate with the Moon, but they are not fixed in inertial space either: they follow the slow precession of the spin axis, about $1.5^\circ$ over three years, and the reduced model (Section~\ref{sec:sims}) and the coverage evaluation follow them. The Moon-fixed system $\mathcal M$ is the DE405 principal-axis system, with the unit vectors $\hat{\mathbf i}$, $\hat{\mathbf j}$, $\hat{\mathbf k}$ along the axes of least, intermediate and greatest moment of inertia; $\hat{\mathbf i}$, close to the mean Earth direction, makes the angle $\theta$ with $\hat{\mathbf I}$. With the monthly physical libration ($\lesssim0.03^\circ$) averaged out, $\hat{\mathbf k}=\hat{\mathbf K}$. All epochs and durations are in UTC on the Earth: one second is one second of UTC, not of a lunar time scale such as the proposed Coordinated Lunar Time. Figure~\ref{fig:frames} sketches these systems together with the orbit angles defined in Section~\ref{sec:vars}; the definitions agree with Ref.~\cite{Hsiao2026mech}.

\subsection{Design variables and constraints}
\label{sec:vars}
The orbit is specified by four design variables: the mean perilune and apolune altitudes $(\bar h_p,\bar h_a)$; the initial inclination $i_0$, the osculating inclination to the lunar equator of date at the epoch, whose mean value $\bar i$ differs from it by a monthly term and changes as the equator precesses; and the insertion phase $\psi_0=\Omega_0-\theta_0$, which is the node of the initial orbit plane on this equator measured from $\hat{\mathbf i}$. Throughout, plain symbols denote osculating elements, a bar denotes mean (averaged) elements and a subscript 0 the value at the epoch. Mean elements are the elements with the short-period (orbital) and monthly (tesseral, forced) oscillations removed, and the mean apsides are $\bar h_{p,a}=\bar a(1\mp\bar e)-R_M$; the mean semimajor axis $\bar a$ is constant in the averaged problem; the mean altitude $\bar h=(\bar h_p+\bar h_a)/2=\bar a-R_M$ is therefore a property of the semimajor axis, not the mean of the actual lowest and highest altitudes, which include the slow rotation of the eccentricity vector and the forced term. The insertion is assumed to target the mean, not the osculating, eccentricity, which the previous study \cite{Hsiao2026mech} showed to remove most of the node dependence of the perilune margin. As in the previous study, every orbit starts at perilune with its mean perilune at the northernmost point of the orbit, $\bar\omega_0=90^\circ$. The node and the insertion time are treated as free: the lunar orbit insertion that realizes them is outside the scope of this paper.

The design rules refer to the mean inclination, the orbits to the initial one. For the $60\times200$~km orbit the previous study \cite{Hsiao2026mech} gives
\begin{equation}
\bar i\approx i_0-0.606^\circ\cos2\psi_0 ,
\label{eq:ibar}
\end{equation}
so $\bar i$ is $0.61^\circ$ below $i_0$ for $\psi_0=0^\circ$ and $180^\circ$ and $0.61^\circ$ above it for $90^\circ$ and $270^\circ$.

The inclination is bounded below by the latitude belt, $i_0\ge70^\circ$ (or $i_0\le110^\circ$), so that the orbit reaches $|\varphi|=70^\circ$; we consider prograde inclinations from $76^\circ$ to $80.5^\circ$, where the search is concentrated, and use the frozen-center curve to argue about the rest. The mission lasts three lunar years (36 synodic months, 1063~days) from the epoch 2043-09-10 00:00:00~UTC, and no maneuvers are performed after the insertion.

The safety floor $h_f$ is applied to the lowest altitude over the whole mission, $h_{\min}\ge h_f$. We use $h_f=30$~km as the reference value. Note that $h_f$, like $h_{\min}$, is by definition measured from $R_M$, so the GMAT altitudes should be compared with $(h_f-0.2)$~km. We nevertheless compare them with $h_f$ itself, which is the stricter condition for safety. The floor is treated as a post-processing parameter: every computed orbit is stored with its lowest altitude, and the maps can be redrawn for any floor without new propagations.

\subsection{Simulation settings}
\label{sec:sims}
\label{sec:model}
Two propagators are used. The design search and the tests of the theory use the nonsingular single-averaged model of the previous study \cite{Hsiao2026mech}: the LP165P field \cite{Konopliv2001} to degree and order 50 rotated with the DE405 libration angles \cite{Standish1998} exactly as in GMAT R2026a, the Earth as a third body, and the equations averaged over the mean anomaly only, so that the lunar rotation and the tesseral terms are kept. The integration step is 0.5~day; a step of 1~day does not resolve the high-degree tesseral terms and changes the lowest altitude by several kilometers. One three-year run takes about seven minutes, and in the previous study this model reproduced the mission-minimum perilune altitude of twenty full-force GMAT runs within 0.5~km. We call it the reduced model.

The full-force simulations and verifications are made with GMAT, with the force model of the previous study: the same field and lunar rotation and the Earth, with the Sun and solar radiation pressure added, over three lunar years from the epoch.

In both, the initial osculating state is obtained from the mean elements by adding the forced eccentricity of the tesseral terms at the insertion phase to the eccentricity vector, leaving the semimajor axis, inclination and node unchanged, which realizes the mean-eccentricity targeting \cite{Hsiao2026mech}; the inclination and the node are referred to the DE405 spin axis and $\hat{\mathbf i}$ at the epoch. According to their conditions the GMAT runs form five groups: W1--W5, the recommended design and its variations (Table~\ref{tab:gmat}); V000--V300, a $60\times230$~km orbit at $80.5^\circ$, labeled by the node $\Omega_0$ in degrees (Table~\ref{tab:vruns}); B1--B8, the orbits of the blind test (Table~S9); L1--L6, the orbits of the second locked test (Table~\ref{tab:lock2}); and designs (a) and (b) with the six $\pm0.25^\circ$ runs of the longitude study (Table~\ref{tab:lon}). The initial states of all runs are listed in Table~S1 of the Supplementary material.

\section{Slow dynamics and semi-analytical prediction}
\label{sec:pred}
This section develops the theory used throughout the paper. From the slow dynamics of the eccentricity we derive the frozen center and its zero line, screening estimates of the lowest altitude and the coverage, and a second-order correction that yields a circulation condition and a prediction of the coverage and the lowest altitude. The estimates apply to eccentric low lunar orbits with mean altitudes of about 105--255~km and inclinations of $73^\circ$--$85^\circ$.

\subsection{Frozen center and hemispheric balance}
\label{sec:theory_fc}
The slow eccentricity vector $\bar\varepsilon=\bar e\,\mathrm e^{\mathrm i\bar\omega}$ of a low lunar orbit rotates about the frozen center $\varepsilon_c$, the eccentricity vector of the frozen orbit at the same inclination \cite{Cutting1978,ElipeLara2003,Hsiao2026mech}. With the zonal terms and the Earth the center lies close to the axis $\bar\omega=90^\circ$, and we write $\eta_c$ for its signed coordinate along that axis ($\eta_c>0$ on the side $\bar\omega=90^\circ$). If the slow contour is approximated by a circle of radius $\rho$ about the center, a slow vector starting at $\bar\omega_0=90^\circ$ with eccentricity $\bar e_0$ has $\rho=|\bar e_0-\eta_c|$ and
\begin{equation}
\bar\varepsilon(\bar\omega')\approx\eta_c\,\mathrm i+\rho\,\mathrm e^{\mathrm i\bar\omega'},\qquad
\bar e_{\max}\approx\rho+|\eta_c|,\quad \bar e_{\min}\approx\big|\rho-|\eta_c|\big| ,
\label{eq:incl_emod}
\end{equation}
where $\bar\omega'$ is the angle of the rotation about the center. For a circulating orbit the slow eccentricity is therefore largest when the perilune is on one side of the line of nodes and smallest on the other, and the variation over one circulation is about $2|\eta_c|$. Since the argument of latitude of the perilune is $\bar\omega$, the perilune is in the northern hemisphere for $0<\bar\omega<180^\circ$. With $\eta_c>0$ the eccentricity is largest when the perilune is in the north, so the north is crossed at both low and high altitudes, whereas the south, crossed near perilune only when the eccentricity is smallest, is never reached at low altitude and is crossed near apolune at its largest altitude.

\subsection{Quadratic-in-$\bar e$ slow potential}
\label{sec:pred_pot}
Two different orders appear in Sections~\ref{sec:pred_pot}--\ref{sec:pred_exact}, and we keep them apart. ``Quadratic-in-$\bar e$'' refers to the truncation of the averaged potential in the eccentricity (terms up to $\bar e^2$); ``first-order'' and ``second-order'' refer to the averaging over the fast angles, that is, to the order in the small ratio of the rotating (tesseral) terms to the slow dynamics. The expansion below is first-order averaging with a quadratic-in-$\bar e$ potential.
Averaged over the mean anomaly and the node--Moon phase, the zonal part of the disturbing function at fixed $\bar a$ is
\begin{equation}
\bar R_Z=-\frac{\mu}{\bar a}\sum_{l=2}^{50}J_l\Big(\frac{R_M}{\bar a}\Big)^{l}(1-\bar e^2)^{1/2-l}\,
\big\langle(1+\bar e\cos f)^{l-1}P_l(\sin \bar i\sin u)\big\rangle_f,
\label{eq:pred_RZ}
\end{equation}
with $u=\bar\omega+f$,
and the month-averaged Earth term for a circular, equatorial lunar orbit about the Earth is
\begin{equation}
\bar R_E=\frac{n_E^2\bar a^2}{16}\Big[(2+3\bar e^2)(3\cos^2 \bar i-1)+15\bar e^2\sin^2 \bar i\cos 2\bar\omega\Big],
\label{eq:pred_RE}
\end{equation}
where $n_E$ is the mean motion of the Earth about the Moon. The slow system has one degree of freedom: $\bar a$ and $H=\sqrt{1-\bar e^2}\cos \bar i$ are constant. In $\xi=\bar e\cos\bar\omega$, $\eta=\bar e\sin\bar\omega$, at fixed $H$ (so that $\cos \bar i\approx\cos \bar i_*\,(1+\bar e^2/2)$, $\bar i_*$ being the inclination at $\bar e=0$),
\begin{equation}
K(\xi,\eta)=\bar R_Z+\bar R_E\approx K_0+c_1\eta+c_2(\xi^2+\eta^2)+c_3(\xi^2-\eta^2),
\label{eq:pred_K}
\end{equation}
with
\begin{align}
c_1&=-\frac{\mu}{\bar a}\sum_{l\ \mathrm{odd}}J_l\Big(\frac{R_M}{\bar a}\Big)^{l}(l-1)\,T_l(\bar i),\nonumber\\
c_2&=-\frac{\mu}{\bar a}\sum_{l\ \mathrm{even}}J_l\Big(\frac{R_M}{\bar a}\Big)^{l}\Big[l-\tfrac12+\tfrac{(l-1)(l-2)}{4}\Big]E_l(\bar i)\nonumber\\
&\quad+\frac{3n_E^2\bar a^2}{16}(3\cos^2 \bar i-1)+\frac{\cos \bar i}{2}\frac{\partial K_0}{\partial\cos \bar i},\label{eq:pred_c}\\
c_3&=-\frac{\mu}{\bar a}\sum_{l\ \mathrm{even}}J_l\Big(\frac{R_M}{\bar a}\Big)^{l}\frac{(l-1)(l-2)}{4}\,W_l(\bar i)+\frac{15n_E^2\bar a^2}{16}\sin^2 \bar i,\nonumber
\end{align}
where $K_0$ is the part of $K$ at $\bar e=0$; the last term of $c_2$ follows from substituting $\cos \bar i\approx\cos \bar i_*(1+\bar e^2/2)$ into $K_0$. The inclination functions are averages over the argument of latitude $u$. By the addition theorem of the Legendre functions, with $\sin \bar i\sin u=\cos \bar i\cos\frac{\pi}{2}+\sin \bar i\sin\frac{\pi}{2}\cos(u-\frac{\pi}{2})$, they are
\begin{equation}
\begin{aligned}
E_l&=\langle P_l(\sin \bar i\sin u)\rangle_u=P_l(0)\,P_l(\cos \bar i),\\
T_l&=\langle \sin u\,P_l(\sin \bar i\sin u)\rangle_u=\frac{P_l^1(0)\,P_l^1(\cos \bar i)}{l(l+1)},\\
W_l&=\langle \cos2u\,P_l(\sin \bar i\sin u)\rangle_u=-\frac{(l-2)!}{(l+2)!}\,P_l^2(0)\,P_l^2(\cos \bar i),
\end{aligned}
\label{eq:pred_incfun}
\end{equation}
so that $c_1$, $c_2$ and $c_3$ are explicit sums of associated Legendre functions of $\cos \bar i$; $T_l$ vanishes for even $l$ and $E_l$, $W_l$ for odd $l$. The odd zonal terms give $c_1$; the even zonal terms and the Earth give $c_2$ and $c_3$. Setting the gradient of Eq.~\eqref{eq:pred_K} to zero gives the frozen center and the shape and rotation rate of the slow contour:
\begin{equation}
\eta_c=-\frac{c_1}{2(c_2-c_3)},\qquad
\kappa=\sqrt{\frac{c_2-c_3}{c_2+c_3}},\qquad
\nu=\frac{2\sqrt{(c_2+c_3)(c_2-c_3)}}{n\bar a^2}.
\label{eq:pred_ec}
\end{equation}
The level curves are ellipses $(c_2+c_3)\xi^2+(c_2-c_3)(\eta-\eta_c)^2=\mathrm{const}$ centered on $(0,\eta_c)$. The contour through the insertion point $(0,\bar e_0)$ has the semi-axis $\rho=|\bar e_0-\eta_c|$ along $\eta$ and $\kappa\rho$ along $\xi$, and it is traversed retrogradely at the rate $\nu$. Equation~\eqref{eq:pred_ec} is the analytic form of the design chart. Equation~\eqref{eq:pred_ec} also shows why the zero line exists: $\eta_c$ vanishes where the odd zonal sum $c_1$ changes sign, independently of the even terms and of the Earth. Compared with the classical frozen eccentricity and the numerically computed frozen orbits discussed below, Eq.~\eqref{eq:pred_ec} gives a closed form for the frozen center together with the shape and rotation rate of the contour around it, its dependence on the semimajor axis (the zero line of Fig.~\ref{fig:chart}), and the bounds on margin and coverage that follow.

Truncated at degree~3 and without the Earth, Eq.~\eqref{eq:pred_ec} reduces to the classical frozen eccentricity $\eta_c=-J_3R_M\sin \bar i/(2J_2\bar a)$ \cite{Cutting1978}; the frozen orbits of the full lunar zonal field have been computed numerically, as solutions of the doubly averaged equations, by root finding in the eccentricity--inclination plane \cite{ElipeLara2003,LaraISSFD2009,Lara2011,Abad2009}. In particular, Lara et al.\ \cite{LaraISSFD2009} found a circular frozen orbit near $84.5^\circ$ for $\bar a=1861$~km in the $50\times0$ field with the Earth, which matches our high-inclination zero. Equation~\eqref{eq:pred_ec} recovers this classical result when truncated, which also checks the fixed-$H$ term of $c_2$.

\subsubsection*{Extent of the zero line}
With Eq.~\eqref{eq:pred_incfun}, the zero line of the frozen center is the solution of a single equation in $(\bar i,\bar a)$,
\begin{equation}
\sum_{l\ \mathrm{odd}}J_l\Big(\frac{R_M}{\bar a}\Big)^{l}\frac{l-1}{l(l+1)}\,P_l^1(0)\,P_l^1(\cos \bar i)=0,
\label{eq:pred_zero}
\end{equation}
which does not involve the even zonal terms or the Earth. Because the terms of degree $l$ fall as $(R_M/\bar a)^l$, the balance of the odd terms, and hence the zero, moves with altitude. Solving Eq.~\eqref{eq:pred_zero} over a wider range of mean altitudes than Fig.~\ref{fig:chart} shows that the two near-polar zeros approach each other and merge at a mean altitude of 266~km and $\bar i=80.5^\circ$, the inclination where $\eta_c$ is largest at low altitude. Above this altitude $\eta_c<0$ for all inclinations between $74^\circ$ and $88^\circ$, and no near-polar orbit has a symmetric coverage. The zero-line rule therefore applies to orbits with mean altitudes below about 266~km. Above it, the best choice is the inclination of smallest $|\eta_c|$, at $80.4$--$82.4^\circ$, and its cost in margin must be accepted. In the far limit, only $J_3$ remains and Eq.~\eqref{eq:pred_zero} reduces to $P_3^1(\cos \bar i)=0$, the critical inclination $63.4^\circ$, which the zero approaches from below at mean altitudes above 700~km.

The sensitivity of the zero line to the gravity model and to the truncation degree is given in Supplementary Section~S6.

\subsection{Screening estimates of margin and coverage}
\label{sec:pred_bounds}
Let $A=|\delta\varepsilon|_{\max}$ be the amplitude of the monthly forced eccentricity of the tesseral harmonics, computed as in the previous study \cite{Hsiao2026mech}; here $A$ is dimensionless, and $aA$ is the perilune-altitude amplitude that the previous study denotes by $A$ (km). It depends almost only on the mean altitude and the inclination and is tabulated in Table~S6, which closes the estimates without any per-orbit computation.

The estimates below are bounds of this approximation, the first-order slow contour plus a forced term of amplitude $A$, and not rigorous bounds of the full dynamics; they enclose the eccentricity vectors admitted by the reduced model without requiring the contour to be traversed completely. At a crossing of a latitude $\varphi$ with argument of latitude $u$ ($\sin u=\sin\varphi/\sin \bar i$, both hemispheres and both directions), the altitude $\bar h-\bar a(\xi\cos u+\eta\sin u)$ with $\bar h=\bar a-R_M$ then stays in the band
\begin{equation}
\big|\,h-\bar h+\bar a\eta_c\sin u\,\big|\le \bar a\,r(u),\qquad
r(u)=\rho\sqrt{\kappa^2\cos^2u+\sin^2u}+A .
\label{eq:pred_band}
\end{equation}
The band is first order in $\bar e$: the exact conic adds terms of order $\bar a\bar e^2\sin^2(u-\bar\omega)$, at most 2.6~km for $\bar e=0.0375$ and about 10--11~km for the $60\times350$ and $70\times350$~km orbits ($\bar e=0.072$--$0.075$). The lowest altitude of Eq.~\eqref{eq:pred_low} is the perilune $\bar a(1-\bar e)$ and does not have this error. Two estimates follow without propagation:
\begin{enumerate}
\item Screening estimate (lower bound in the averaged approximation) of the lowest altitude:
\begin{equation}
h_{\min}\ \ge\ \bar a\,(1-\bar e^{\rm ell}_{\max}-A)-R_M,
\label{eq:pred_low}
\end{equation}
where $\bar e^{\rm ell}_{\max}=\max_\vartheta\big\|(\kappa\rho\cos\vartheta,\ \eta_c+\rho\sin\vartheta)\big\|\le|\eta_c|+\max(1,\kappa)\rho$ is the largest eccentricity on the ellipse.
\item Screening estimate (upper bound in the averaged approximation) of the coverage: the number of altitude bins that overlap the bands of Eq.~\eqref{eq:pred_band}, summed over the cells.
\end{enumerate}
The band of Eq.~\eqref{eq:pred_band} also gives a screening criterion for full coverage with a floor $h_f$. It is not a strict necessary condition: the step below replaces the lowest altitude by its circular-contour estimate, whereas Eq.~\eqref{eq:pred_low} is a lower bound on it. With $\kappa\approx1$, the lowest bin of the shell is reached at the latitude nearest the equator in the hemisphere raised by $\eta_c$ only if $\bar h+\bar a|\eta_c|s_1-\bar a(\rho+A)\le h_1+\Delta h$, where $s_1=\sin\varphi_{\min}/\sin \bar i$ and $\Delta h=10$~km is the bin width. Since $h_{\min}\approx\bar h-\bar a(|\eta_c|+\rho+A)$, an orbit that covers the whole shell is expected to have
\begin{equation}
h_{\min}\ \lesssim\ h_1+\Delta h-\bar a\,|\eta_c(\bar i,\bar a)|\,\Big(1+\frac{\sin\varphi_{\min}}{\sin \bar i}\Big).
\label{eq:pred_nec}
\end{equation}
The last term is the margin lost to the hemispheric asymmetry (Table~\ref{tab:margin}). Choosing the mean inclination on the zero line of $\eta_c$ removes it; above the merger of the zeros it cannot be removed.

\begin{table}[htbp]
\centering
\small
\caption{Margin lost to the hemispheric asymmetry, the last term of Eq.~\eqref{eq:pred_nec}, with the mission value $\varphi_{\min}=20^\circ$. Above 266~km the inclination is that of smallest $|\eta_c|$.}
\label{tab:margin}
\vspace{4pt}
\setlength{\tabcolsep}{4pt}
\begin{tabular}{|l|*{10}{c|}}
\hline
$\bar h$ (km) & 130 & 130 & 130 & 130 & 130 & 280 & 300 & 350 & 400 & 500 \\
\hline
$\bar i$ (deg) & 75.9 (W1) & 76.5 & 77.0 & 78.0 & 80.5 & \multicolumn{5}{c|}{80.4--82.4} \\
\hline
margin (km) & 5 & 2 & 9 & 24 & 42 & 2 & 5 & 10 & 13 & 17 \\
\hline
\end{tabular}
\end{table}

\subsection{Second-order center correction: effective zero line, circulation and coverage}
\label{sec:pred_exact}
The closed form of Section~\ref{sec:pred_pot} is a first-order theory: it averages the tesseral harmonics out and keeps only the zonal terms and the Earth. Propagation shows that this is not enough near the zero line. For W1 the slow vector of a three-year run of the reduced model, filtered over 27.3~days, circles about $(\xi,\eta)=(-0.0007,\,+0.0028)$, whereas the first-order frozen center at the same mean inclination is $(0.0001,\,-0.0020)$; the two differ in sign along $\eta$. The missing part is the effect of the tesseral harmonics on the slow motion at second order. This section derives it and uses it to predict the zero line, circulation and coverage without propagation.

\subsubsection{First-order part}
We evaluate the zonal part, Eq.~\eqref{eq:pred_RZ}, exactly in $\bar e$ (the mean-anomaly average is taken through the true anomaly), and replace Eq.~\eqref{eq:pred_RE}, which places the Earth in the lunar equator, by the quadrupole of a perturber on a circular orbit inclined to it,
\begin{equation}
\begin{gathered}
\bar R_E=\frac{n_E^2\bar a^2}{16}\Big[(2+3\bar e^2)(3\cos^2 J-1)+15\bar e^2\sin^2 J\cos2\bar\omega_J\Big],\\
\cos J=\cos \bar i\cos\iota_E+\sin \bar i\sin\iota_E\cos(\bar\Omega-\Omega_E),
\end{gathered}
\label{eq:exact_RE}
\end{equation}
where $J$ is the angle between the orbit plane and the plane of the Earth's orbit, $\bar\omega_J$ the argument of perilune measured from their mutual node, $\iota_E=6.87^\circ$ the tilt of the Earth's orbit to the lunar equator at the 2043 epoch (its mean value is $6.68^\circ$), and $\Omega_E$ its node. With the tilt, $\bar R_E$ depends on the node, the potential is no longer axially symmetric about the lunar pole, and $H$ is no longer conserved. We freeze the node at its mean value at insertion and $H$ at its value there, which makes Eq.~\eqref{eq:exact_eom} a local one-degree-of-freedom surrogate rather than an exact reduction. The node regresses by about $240^\circ$ over the mission (W1), but the dependence of the frozen center on it is small: over a full cycle of $\bar\Omega$ the first-order center of the $60\times200$~km orbit changes by at most 0.0003 in $\eta$ and 0.0005 in $\xi$ at $\bar i=75.9^\circ$ and $78^\circ$, below the center error scale of 0.0013 (Supplementary Section~S8). The surrogate enters the second-order center, Eq.~\eqref{eq:exact_dc}, the contour quadrature and the coverage prediction; its error is contained in the propagated validation, not estimated separately; the small node dependence of the center is evidence, not an error bound for the evolution of $H$, the contour shape or the accumulated phase. At fixed $\bar a$, $H$ and node the slow vector follows the level sets of $K=\bar R_Z+\bar R_E$ in the $(\xi,\eta)$ plane,
\begin{equation}
\dot\xi=-k\,\frac{\partial K}{\partial\eta},\qquad \dot\eta=k\,\frac{\partial K}{\partial\xi},\qquad k=\frac{\sqrt{1-\bar e^2}}{n\bar a^2}.
\label{eq:exact_eom}
\end{equation}

\subsubsection{Second-order averaging}
Write the single-averaged equations of Section~\ref{sec:model} as $\dot{\boldsymbol x}=\boldsymbol f(\boldsymbol x,t)$, with $\boldsymbol x=(\bar a,\xi,\eta,\bar i,\bar\Omega)$ referred to the lunar equator of the epoch and $\boldsymbol f$ periodic in $t$ with the sidereal month through the lunar rotation and the motion of the Earth. With the near-identity transformation $\boldsymbol x=\boldsymbol y+\boldsymbol u(\boldsymbol y,t)$, the averaged equations to second order are
\begin{equation}
\dot{\boldsymbol y}=\bar{\boldsymbol f}(\boldsymbol y)+\big\langle \mathrm D\boldsymbol f(\boldsymbol y,t)\,\boldsymbol u(\boldsymbol y,t)\big\rangle_t,\qquad \boldsymbol u=\int\big(\boldsymbol f-\bar{\boldsymbol f}\big)\,\mathrm dt,\quad\langle\boldsymbol u\rangle_t=0 .
\label{eq:exact_second}
\end{equation}
The first term is the full five-variable average; its restriction to $(\xi,\eta)$ at frozen $\bar a$, $H$ and node is the surrogate of Eqs.~\eqref{eq:exact_RE} and~\eqref{eq:exact_eom}. The second term moves the frozen center by
\begin{equation}
\delta\boldsymbol c^{(2)}=-\mathsf M^{-1}\big\langle\mathrm D\boldsymbol f\,\boldsymbol u\big\rangle_{\xi,\eta},
\label{eq:exact_dc}
\end{equation}
where $\mathsf M$ is the $2\times2$ Jacobian of the $(\xi,\eta)$ components of $\bar{\boldsymbol f}$ with respect to $(\xi,\eta)$ at the center, $\bar a$, $\bar i$ and $\bar\Omega$ held fixed, and the $(\xi,\eta)$ components of $\langle\mathrm D\boldsymbol f\,\boldsymbol u\rangle$ are used, with $\mathrm D\boldsymbol f$ the full $5\times5$ Jacobian. The difference between the conventions concerns only the surface on which $\boldsymbol c^{(1)}$ and $\mathsf M$ are evaluated, fixed $\bar i_0$ or fixed $H_0$; $\mathrm D\boldsymbol f$ in Eq.~\eqref{eq:exact_dc} is the full derivative and is not affected. These derivatives are taken at fixed $\bar i$, as implemented, whereas the contour of Eq.~\eqref{eq:exact_RE} holds $H$ fixed, so that $\bar i$ varies with $\bar e$ along it; the two conventions differ by $(\partial\bar{\boldsymbol f}/\partial \bar i)(\partial \bar i/\partial(\xi,\eta))_H$, which is of order $\bar e\cot \bar i$ relative to the inclination sensitivity. We keep the fixed-$\bar i$ convention and treat the difference as part of the center uncertainty. The same transformation gives the mean elements of the insertion state, $\boldsymbol y_0=\boldsymbol x_0-\boldsymbol u(\boldsymbol x_0,t_0)$, and in particular the mean inclination $\bar i$ that Eq.~\eqref{eq:ibar} approximates. We evaluate Eq.~\eqref{eq:exact_second} with the LP165P field to degree and order~50 and the Earth, sampling the month at 128 points, more than twice the highest tesseral order, so that no harmonic of the lunar rotation is aliased into the average.

The uncertainty of the shift and its source in the tesseral field are given in Supplementary Section~S8.

\subsubsection{Mean inclination}
The mean inclination of the second-order theory refines Eq.~\eqref{eq:ibar}. Table~\ref{tab:ibarharm} gives the harmonics of $\bar i-i_0$ over the insertion phase. The odd harmonics, from the tesseral harmonics of order~3 and~5, distinguish $\psi_0=0^\circ$ from $180^\circ$, which Eq.~\eqref{eq:ibar} treats alike: for the $60\times200$~km orbit at $i_0=76.5^\circ$ the mean inclination is $i_0-0.28^\circ$ at $\psi_0=0^\circ$ and $i_0-0.60^\circ$ at $180^\circ$. Over all phases and the four orbits computed (mean altitudes 130--205~km, $i_0=76.5^\circ$--$80.5^\circ$), Eq.~\eqref{eq:ibar} differs from the second-order mean inclination by $-0.14^\circ$ to $+0.32^\circ$. Below, the second-order mean elements are used in place of Eq.~\eqref{eq:ibar}.

\begin{table}[htbp]
\centering
\small
\caption{Harmonics of $\bar i-i_0$ over the insertion phase $\psi_0$ (second-order mean elements, mean altitudes 130--205~km). The second harmonic is the $\cos2\psi_0$ term of Eq.~\eqref{eq:ibar}, whose coefficient is $0.606^\circ$.}
\label{tab:ibarharm}
\setlength{\tabcolsep}{2.5pt}
\begin{tabular}{l*{6}{c}}
\toprule
harmonic of $\psi_0$ & 1 & 2 & 3 & 4 & 5 & 6 \\
\midrule
amplitude (deg) & $<0.01$ & 0.50--0.56 & 0.08--0.11 & 0.06--0.09$^{a}$ & 0.04--0.05 & 0.03--0.05$^{a,b}$ \\
\bottomrule
\end{tabular}

\smallskip
{\footnotesize $^a$ Sign opposite to the $\cos2\psi_0$ term. $^b$ Nyquist harmonic of the $30^\circ$ sampling in $\psi_0$.}
\end{table}

\subsubsection{Effective zero line}
With the shift added, the frozen center lies on the origin along $\eta$ where $\eta_{c}(\bar i,\bar a)+\delta\eta_2(\bar i,\bar a)=0$. Table~\ref{tab:zero2} gives this effective zero line. It lies $1.3^\circ$--$1.5^\circ$ below the first-order zero of Eq.~\eqref{eq:pred_zero} at all mean altitudes from 130 to 230~km and depends on the insertion phase by less than $0.1^\circ$. On the high-inclination branch the shift is small and negative, and the zero near $84.5^\circ$ moves by only $0.1^\circ$--$0.15^\circ$. 

\begin{table}[htbp]
\centering
\small
\caption{First-order and effective second-order zero lines (mean inclination, deg) for $\psi_0=0^\circ$, $90^\circ$ and $180^\circ$; ranges are over $\psi_0$.}
\label{tab:zero2}
\begin{tabular}{lccc}
\toprule
$\bar h$ (km) & first order & second order & uncertainty \\
\midrule
130 & 76.3 & 75.0--75.1 & $\pm0.3$ \\
155 & 76.5 & 75.2--75.3 & $\pm0.35$ \\
180 & 76.8 & 75.5--75.6 & $\pm0.4$ \\
205 & 77.3 & 75.9--76.0 & $\pm0.45$ \\
230 & 77.9--78.0 & 76.5--76.6 & $\pm0.5$ \\
\bottomrule
\end{tabular}
\end{table}

\subsubsection{Circulation}
The periapsis circulates only if the level set through the insertion point $(0,e_0)$ encloses the origin. The level set is star-shaped about the second-order frozen center $\boldsymbol c^{(2)}$; let $\rho^{(2)}$ be its radius along the ray from $\boldsymbol c^{(2)}$ toward the origin, found from the level-set equation. The contour clears the origin by
\begin{equation}
m_2=\rho^{(2)}-|\boldsymbol c^{(2)}| .
\label{eq:exact_m}
\end{equation}
For a circular contour $\rho^{(2)}=|(0,e_0)-\boldsymbol c^{(2)}|$; we use the actual contour. The contour is constructed as follows. The second-order theory supplies a center, not a second-order scalar potential, so we use the first-order potential $K$ of Eq.~\eqref{eq:exact_eom}, with the second-order mean inclination and node of the insertion state, re-centred at $\boldsymbol c^{(2)}$ by a linear term: $K'=K+\boldsymbol\lambda\cdot(\xi,\eta)$ with $\boldsymbol\lambda=-\nabla K(\boldsymbol c^{(2)})$, so that $\boldsymbol c^{(2)}$ is the stationary point of $K'$. The contour is the level set $K'=K'(0,e_0)$ through the insertion point, taken in mean eccentricity. On each ray from $\boldsymbol c^{(2)}$ its radius is the smallest positive root of $K'(\boldsymbol c^{(2)}+r\boldsymbol d)=K'(0,e_0)$, bracketed by a scan of $r$ from 0.02 to 4 times $|(0,e_0)-\boldsymbol c^{(2)}|$ and refined by bisection. We call it the center-corrected contour: it is a level set of the linearly corrected first-order potential, not a rigid translation of the nonlinear first-order contour, and not a contour of a second-order scalar potential. Keeping the linear center correction while omitting the second-order changes of the contour shape and of the rotation frequency is an approximation; the theory is second order in the center only. Circulation requires
\begin{equation}
m_2>0 .
\label{eq:exact_circ}
\end{equation}

The rotation over the mission is estimated with the same center-corrected surrogate: Eq.~\eqref{eq:exact_eom} with $\nabla K$ replaced by $\nabla K'=\nabla K+\boldsymbol\lambda$, integrated from the insertion point at the second-order mean inclination and node, and the rotation measured over days 14--1049 as in GMAT. The $K'$ flow preserves the center-corrected contour, which the original $K$ flow does not. The coverage prediction does not use this timing: it takes the extremes of the center-corrected contour swept completely, so the rotation estimate and the coverage refer to the same contour but only the first depends on the speed along it.

\subsubsection{Coverage and lowest altitude}
The crossing altitudes combine two motions with different time scales: the slow vector moves along its contour over years, the forced term of Section~\ref{sec:pred_bounds} cycles over a month. Near the slow extreme of a crossing the forced term therefore takes all its phases, and the extreme crossing altitude of a latitude in one hemisphere is the sum of two extremes. The first is that of the center-corrected contour through the insertion point, swept completely. The second is that of the forced altitude change $-\bar a\,\mathrm{Re}[\delta\varepsilon(\psi)\,\mathrm e^{-\mathrm iu}]$ at the crossings of that latitude and hemisphere, from the Fourier series of the forced eccentricity. Counting the bins between the two sums gives the coverage, and the smallest sum the belt minimum $\hat h_{\rm belt}$, the lowest crossing altitude over the latitudes of the belt, without propagation; it replaces the bands of Eq.~\eqref{eq:pred_band} where a prediction rather than a bound is needed.

\section{Coverage evaluation and design set}
\label{sec:method}
\subsection{Coverage evaluation}
\label{sec:covcomp}
The mean elements are sampled every 0.0876~day (about one revolution). At each sample the crossing altitude of each sampled latitude is computed from the conic, $h=\bar a(1-\bar e^2)/[1+\bar e\cos(u-\bar\omega)]-R_M$, at the two arguments of latitude of Section~\ref{sec:pred_bounds}, and marked in a matrix of 1-km bins of presented altitude. Any shell $[h_1,h_2]$ with integer kilometer bounds and any bin width that is a whole number of kilometers can then be evaluated from the same matrix; a crossing at altitude $h$ is counted in the shell if $h_1\le h<h_2$, and crossings outside the shell are ignored. The net rotation $\Delta\bar\omega$ of the slow periapsis is computed as in the previous study \cite{Hsiao2026mech}: the eccentricity vector about the lunar equator of date is smoothed with a 27.3-day running mean, its angle is unwrapped, and $\Delta\bar\omega$ is the difference between the first and last filtered values (days 14--1049). Short-period variations within a revolution are not represented in the averaged elements, so the cell counts are estimates. The GMAT runs are counted in the same way, from their osculating elements referred to $\mathcal E$ at every perilune passage (one output per revolution); these counts therefore test the propagation, not the conic reconstruction itself.

\subsection{Design set}
\label{sec:search}
The search covers 102 orbits (Table~\ref{tab:grid}). The $60\times200$~km orbit was computed at seven inclinations between $76^\circ$ and $80.5^\circ$, mostly at four insertion phases; the mean apsides were varied at $76.5^\circ$ and $80.5^\circ$, the two inclinations that represent a frozen center near the origin and far from it; a few orbits at $76^\circ$, $77^\circ$ and $78^\circ$ test the inclination sensitivity at larger apolunes; and four orbits at $77^\circ$--$77.5^\circ$ with apolunes of 300--350~km were added to test the design rule of Section~\ref{sec:chart}. The grid is not a full product, so the coverage maps below are lower bounds on what a finer search would find.

\begin{table}[htbp]
\centering
\small
\caption{Orbits computed for the coverage maps.}
\label{tab:grid}
\begin{tabular}{lp{0.5\linewidth}l}
\toprule
$i_0$ & Orbit (km) & $\psi_0$ \\
\midrule
$80.5^\circ$ & $50\times\{200,230,260,300,350\}$, $60\times\{200,230,260,300,350\}$ & $0^\circ,90^\circ,180^\circ,270^\circ$ \\
 & $70\times200$ & $0^\circ,90^\circ$ \\
$78^\circ$ & $60\times\{200,230,260\}$ & $0^\circ,90^\circ,180^\circ,270^\circ$ \\
$77^\circ$ & $60\times200$ & $0^\circ,90^\circ,180^\circ,270^\circ$ \\
 & $60\times230$; $60\times300$ & $0^\circ,180^\circ$; $0^\circ,180^\circ$ \\
$77.25^\circ$ & $60\times350$, $70\times350$ & $180^\circ$ \\
$77.5^\circ$ & $60\times350$ & $180^\circ$ \\
$76.75^\circ$, $76.25^\circ$ & $60\times200$ & $0^\circ,180^\circ$ \\
$76.5^\circ$ & $50\times200$; $60\times\{200,230,260\}$ & $0^\circ,90^\circ,180^\circ,270^\circ$ \\
 & $50\times230$, $60\times\{300,350\}$, $70\times300$ & $0^\circ,180^\circ$ \\
 & $70\times\{260,350\}$ & $180^\circ$ \\
$76^\circ$ & $60\times200$ & $0^\circ,90^\circ,180^\circ,270^\circ$ \\
 & $60\times230$; $60\times300$ & $0^\circ,180^\circ$; $180^\circ$ \\
\bottomrule
\end{tabular}
\end{table}

For a shell $[h_1,h_2]$ and floor $h_f$, the best achievable coverage is
\begin{equation}
C^*(h_1,h_2;h_f)=\max_{\mathbf x\in G}\,\Big\{C_{\mathbf x}(h_1,h_2)\;:\;h_{\min}(\mathbf x)\ge h_f\Big\},
\label{eq:cstar}
\end{equation}
where $\mathbf x=(\bar h_p,\bar h_a,i,\psi_0)$ and $G$ is the set of 102 orbits of Table~\ref{tab:grid}. $C^*$ is therefore the best coverage found in the sampled design set; a value below 100\% does not prove that the remaining cells cannot be reached by an orbit outside $G$, and the comparisons between inclinations below are limited to this set.

\section{Inclination as the design variable}
\label{sec:incl}
This section confirms with the reduced model that the frozen center of Section~\ref{sec:theory_fc} controls the coverage through the inclination, and draws the design consequences.

\subsection{Frozen center against inclination}
\label{sec:incl_ec}
\begin{figure}[htbp]
\centering
\includegraphics{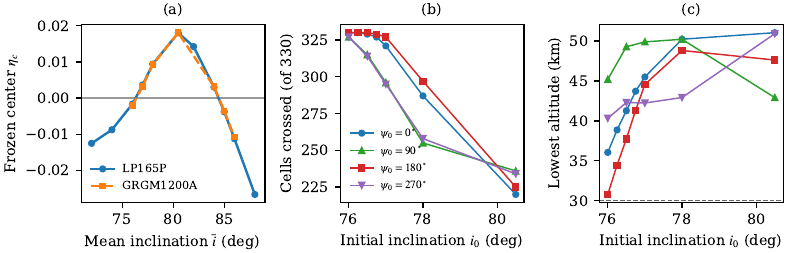}
\caption{(a) Signed coordinate $\eta_c$ of the frozen center against the mean inclination $\bar i$, for the LP165P and GRGM1200A fields. (b) Cells of the 50--200~km shell crossed by the $60\times200$~km orbit and (c) its lowest altitude, against the initial inclination $i_0$ for four insertion phases; the dashed line is the 30-km floor.}
\label{fig:incl}
\end{figure}

Figure~\ref{fig:incl}a shows $\eta_c$ of the reduced slow model of the previous study (zonal terms to degree~50 and the month-averaged Earth, $\psi_0=90^\circ$) against the inclination. It is positive between about $76.3^\circ$ and $84.5^\circ$, with a maximum of 0.018 near $80.5^\circ$, and negative outside. These two zeros are predictions of the month-averaged model, as in the previous study. The GRGM1200A field (Section~\ref{sec:verify_grail}) changes $\eta_c$ by less than $6\times10^{-4}$ and moves the two zeros by less than $0.1^\circ$ (76.42$^\circ$ and 84.49$^\circ$, against $76.33^\circ$ and $84.46^\circ$ with LP165P). A frozen center close to the origin removes the center-offset contribution to the hemispheric asymmetry, Eq.~\eqref{eq:incl_emod}.

\subsection{Hemispheric asymmetry}
\label{sec:incl_asym}
\begin{figure}[htbp]
\centering
\includegraphics{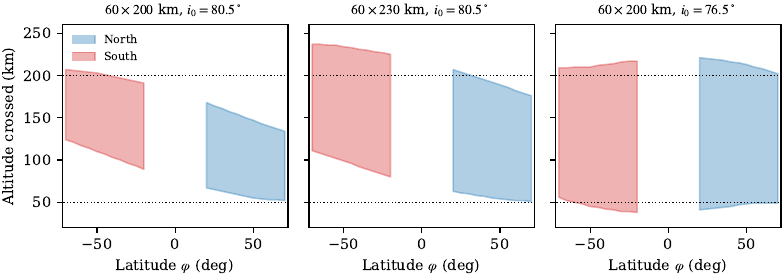}
\caption{Range of altitudes at which each latitude is crossed, northern (blue) and southern (red) hemispheres, for $60\times200$~km at $80.5^\circ$ ($\psi_0=0^\circ$), $60\times230$~km at $80.5^\circ$ ($\psi_0=0^\circ$) and $60\times200$~km at $76.5^\circ$ ($\psi_0=180^\circ$). The dotted lines bound the 50--200~km shell.}
\label{fig:asym}
\end{figure}

Figure~\ref{fig:asym} shows the lowest and highest altitudes at which each latitude is crossed during the mission for the $60\times200$~km orbit at $80.5^\circ$ and $76.5^\circ$, with the mean eccentricity targeted at insertion. At $80.5^\circ$ ($\eta_c=0.018$) the northern latitudes are crossed down to 52--67~km, but the southern ones only down to 89--124~km; conversely, the northern latitudes are not crossed above 134--168~km. The orbit at $\psi_0=0^\circ$ does not circulate ($\Delta\bar\omega=+3^\circ$), but the asymmetry remains for circulating orbits: with a 230-km apolune, for which all six GMAT runs of Table~\ref{tab:vruns} circulated, the southern latitudes are still not crossed below 80--111~km. At $76.5^\circ$ ($\eta_c\approx0$) both hemispheres are crossed from 38--56~km up to 202--221~km. The direct crossing detection in the GMAT trajectory of W1 gives lowest crossings of 41.7--49.8~km in the north and 38.2--56.0~km in the south at latitudes $20^\circ$--$70^\circ$, so the two hemispheres differ by at most about 6~km; the circular-contour hemispheric offset at the mean inclination of W1, $75.9^\circ$ (Eq.~\eqref{eq:ibar}), is about 8~km with the southern side lower. At a crossing of latitude $\varphi$ the slow eccentricity changes the altitude in proportion to $\sin u=\sin\varphi/\sin \bar i$, so at $20^\circ$--$45^\circ$ the expected difference is about $0.55\times8\approx4$~km, south lower, close to the measured 3~km; at $70^\circ$, where the north is lower by 6~km, the phase of the monthly forced term dominates. In the reduced model the same estimate, $0.55\times2\bar a\eta_c(\bar i)$, reproduces the mean difference at $20^\circ$--$45^\circ$ within about 3~km from $74^\circ$ to $80.5^\circ$; on the high-inclination branch it does not.

The asymmetry, not the perilune margin, is what limits the coverage at $80.5^\circ$. Raising the eccentricity makes the orbit circulate, but the variation of the slow eccentricity along the circulation (Section~\ref{sec:theory_fc}) still shifts the southern crossings upward by roughly $2|\eta_c|\bar a\approx70$~km at perilune. Away from the zeros of $\eta_c$ the shell can therefore be covered only by an orbit whose apsides extend well beyond it.

\subsection{Frozen center against inclination and altitude: a design chart}
\label{sec:chart}
\begin{figure}[htbp]
\centering
\includegraphics{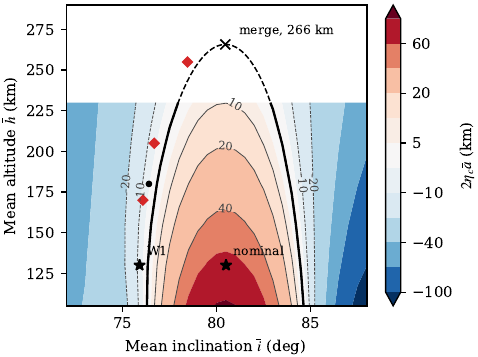}
\caption{Design chart: hemispheric offset $2\eta_c \bar a$ (km) against the mean inclination $\bar i$ and the mean altitude $\bar h$. Thick lines: $\eta_c=0$; dashed line: closed-form zero line, Eq.~\eqref{eq:pred_zero}; cross: merger of the two zeros. Stars: W1 and the $80.5^\circ$ orbit of the previous study; dots: $60\times300$~km at $77^\circ$ and $60\times350$~km at $77.25^\circ$; diamonds: blind-test orbits.}
\label{fig:chart}
\end{figure}

The frozen center depends on the semimajor axis as well as on the inclination. Figure~\ref{fig:chart} shows the signed hemispheric offset $2\eta_c \bar a$, the circular-contour estimate of the difference between the perilune altitudes reached in the two hemispheres, for inclinations from $72^\circ$ to $88^\circ$ and mean altitudes $\bar h$ from 105 to 230~km, computed with the reduced slow model at $\psi_0=90^\circ$. Two features generalize the results above. First, the magnitude of $\eta_c$ falls quickly with altitude: its maximum, near $80.5^\circ$, is 0.029 at a mean altitude of 105~km, 0.018 at 130~km, 0.008 at 180~km and 0.0025 at 230~km, because the high-degree zonal terms that set it decay as $(R_M/\bar a)^l$. Second, the zeros move with altitude: the low-inclination zero is at $76.3^\circ$ for mean altitudes of 105--130~km, $76.5^\circ$ at 155~km, $76.8^\circ$ at 180~km, $77.3^\circ$ at 205~km and $78.0^\circ$ at 230~km, and the high-inclination zero moves from $84.6^\circ$ to $82.9^\circ$.

\subsubsection*{Mean and initial inclination}
The closed form, the chart and the zero line refer to the mean inclination $\bar i$, whereas the orbits are specified by the initial inclination $i_0$; throughout this section the two are related by Eq.~\eqref{eq:ibar}, whose coefficient was derived for the $60\times200$~km orbit, and the second-order mean elements of Section~\ref{sec:pred_exact} differ from it by up to $0.3^\circ$. The recommended orbit W1 has $\bar i\approx75.9^\circ$, about $0.4^\circ$ below the 130-km zero, where the circular-contour hemispheric offset is about $-8$~km instead of $+3$~km at $76.5^\circ$. The design rule below is therefore to be read for $\bar i$, with $i_0=\bar i+0.606^\circ\cos2\psi_0$. In the GMAT runs W1--W5, mean inclinations $0.4^\circ$--$0.9^\circ$ (by Eq.~\eqref{eq:ibar}) below the 130-km zero gave full or nearly full coverage (330 cells for W1, W4 and W5, 329 for W2), and the only run at the zero itself, W3 ($\bar i=76.4^\circ$), lost three cells; this single case is weak evidence for preferring the low side of the zero. The second-order averaging of Section~\ref{sec:pred_exact}, which lowers the zero line, explains this evidence.

This suggests a design rule: for a shell to be covered alike in both hemispheres, choose the mean inclination slightly below the low-inclination zero $\bar i_z(\bar a)$ at the mean altitude of the orbit, rather than a fixed inclination, and set the initial inclination by Eq.~\eqref{eq:ibar}. In a model scan of the $60\times200$~km orbit in steps of $0.1^\circ$ (Fig.~S1), full coverage and the 30-km floor hold together for $\bar i\approx75.4^\circ$--$76.0^\circ$ at $\psi_0=180^\circ$, which contains W1 ($75.9^\circ$), and the coverage is full up to $75.7^\circ$ at $\psi_0=0^\circ$; above this range cells are lost, below it margin. The upper edge is a one-cell effect (329 cells at $\bar i=76.1^\circ$ in the model, 330 at $76.14^\circ$ by direct detection in GMAT, Table~\ref{tab:lon}), and the range is a model result, not a navigation tolerance. The rule refers to the low-inclination branch; below the high-inclination zero $\eta_c$ is positive, so ``slightly below'' has the opposite meaning there.

\subsection{Coverage and margin against inclination}
\label{sec:incl_cov}
Table~\ref{tab:incl} and Fig.~\ref{fig:incl}b,c give the coverage of the 50--200~km shell and the lowest altitude of the $60\times200$~km orbit for inclinations from $76^\circ$ to $80.5^\circ$ and four insertion phases. The coverage falls from 329--330 cells at $76.0^\circ$--$76.5^\circ$ for $\psi_0=0^\circ$ and $180^\circ$ (314--327 for $90^\circ$ and $270^\circ$) to 255--297 at $78^\circ$ (287--297 at $\psi_0=0^\circ$ and $180^\circ$) and 220--236 at $80.5^\circ$, following $|\eta_c|$. The lowest altitude moves the other way, from 42.2--49.9~km at $77^\circ$ to 30.8--45.2~km at $76^\circ$. As Eq.~\eqref{eq:incl_emod} implies for a start at $\bar\omega_0=90^\circ$, the margin decreases as $\eta_c$ decreases. The first-order sign is only a proxy: the margin falls already where the second-order center is still positive. For a start at $\bar\omega_0=270^\circ$ the trend is reversed, and the preferred side of the zero changes accordingly: the $60\times200$~km orbit at $78^\circ$ ($\psi_0=180^\circ$), inserted at $\bar\omega_0=270^\circ$, crosses all 330 cells, against 297 at $\bar\omega_0=90^\circ$, but its lowest altitude falls to 2.2~km, against 48.8~km. At a fixed initial inclination the insertion phase appears to matter: at $76.5^\circ$, $\psi_0=0^\circ$ and $180^\circ$ give 329--330 cells, and $90^\circ$ and $270^\circ$ only 314--315, with a smaller minimum of the slow eccentricity ($\bar e_{\min}=0.019$ against 0.028--0.030). Most of this difference is the shift of the mean inclination, Eq.~\eqref{eq:ibar}: at $90^\circ$ and $270^\circ$ the mean inclination is $77.1^\circ$, $1.2^\circ$ higher than at $0^\circ$ and $180^\circ$. At equal mean inclination the phases are comparable: with $i_0=75.29^\circ$, so that $\bar i=75.9^\circ$ as for W1, the orbits at $\psi_0=90^\circ$ and $270^\circ$ cross all 330 cells with lowest altitudes of 36.9 and 34.6~km (Table~\ref{tab:incl}, row $75.29^\circ$), against 330 and 329 cells and 37.7 and 41.3~km for $\psi_0=180^\circ$ and $0^\circ$ at $76.5^\circ$. At equal mean inclination the phase thus leaves the coverage unchanged and moves the margin by up to about 7~km. The remaining difference between $\psi_0=0^\circ$ and $180^\circ$ at the same initial inclination, a higher margin and one cell less at $0^\circ$, comes from the odd harmonics of the mean inclination (Table~\ref{tab:ibarharm}): at $i_0=76.5^\circ$ the mean inclination is $i_0-0.28^\circ$ at $\psi_0=0^\circ$ and $i_0-0.60^\circ$ at $180^\circ$. The net rotations of the slow periapsis, estimated from the slow vector averaged over a sidereal month, are $-357^\circ$ and $-368^\circ$ for $\psi_0=90^\circ$ and $270^\circ$ (the same estimate gives $-377^\circ$ for W1, against $-371.6^\circ$ in Table~\ref{tab:gmat}), so the orbit at $90^\circ$ falls a few degrees short of one circulation, like W2 at $0^\circ$. All orbits of Table~\ref{tab:incl} between $76^\circ$ and $78^\circ$ circulate ($|\Delta\bar\omega|=355$--$375^\circ$); at $\psi_0=0^\circ$ the net rotation is $355$--$357^\circ$, about $5^\circ$ short of one revolution over the mission, whereas at $\psi_0=180^\circ$ it is 369--375$^\circ$.

The zero near $84.5^\circ$ is not used here. Although $\eta_c\approx0$ there, the slow contour is not a circle about the origin: in the reduced model the eccentricity of the $60\times200$~km orbit rises from 0.0375 to 0.042 along the circulation, which lowers the slow perilune by about 9~km in addition to the forced eccentricity, whereas at $76.3^\circ$ it stays between 0.037 and 0.040. The elongation at $84.5^\circ$ comes mainly from the Earth (without it the eccentricity varies by only 0.0014), whose doubly averaged potential contains a term in $\bar e^2\sin^2 \bar i\cos2\bar\omega$ \cite{Hsiao2026mech}.

\begin{table}[htbp]
\centering
\small
\caption{Coverage of the 50--200~km shell (cells, of 330) and lowest altitude (km) of the $60\times200$~km orbit against the initial inclination $i_0$ and the insertion phase $\psi_0$. The row $75.29^\circ$ was propagated later with the IAU rotation of the Moon.}
\label{tab:incl}
\begin{tabular}{lcccccccc}
\toprule
 & \multicolumn{2}{c}{$\psi_0=0^\circ$} & \multicolumn{2}{c}{$90^\circ$} & \multicolumn{2}{c}{$180^\circ$} & \multicolumn{2}{c}{$270^\circ$} \\
\cmidrule(lr){2-3}\cmidrule(lr){4-5}\cmidrule(lr){6-7}\cmidrule(lr){8-9}
$i_0$ & cells & $h_{\min}$ & cells & $h_{\min}$ & cells & $h_{\min}$ & cells & $h_{\min}$ \\
\midrule
75.29$^\circ$ & -- & -- & 330 & 36.9 & -- & -- & 330 & 34.6 \\
76.00$^\circ$ & 330 & 36.1 & 327 & 45.2 & 330 & 30.8 & 327 & 40.3 \\
76.25$^\circ$ & 330 & 38.9 & -- & -- & 330 & 34.5 & -- & -- \\
76.50$^\circ$ & 329 & 41.3 & 315 & 49.3 & 330 & 37.7 & 314 & 42.3 \\
76.75$^\circ$ & 327 & 43.7 & -- & -- & 329 & 41.3 & -- & -- \\
77.00$^\circ$ & 321 & 45.5 & 296 & 49.9 & 327 & 44.6 & 295 & 42.2 \\
78.00$^\circ$ & 287 & 50.2 & 255 & 50.2 & 297 & 48.8 & 258 & 42.9 \\
80.50$^\circ$ & 220 & 51.1 & 236 & 42.9 & 225 & 47.6 & 234 & 50.9 \\
\bottomrule
\end{tabular}
\end{table}

\section{Coverage maps}
\label{sec:map}
\subsection{Best achievable coverage}
\label{sec:map_cstar}
Figure~\ref{fig:map} shows the best coverage found in the design set, $C^*(h_1,h_2;h_f)$ of Eq.~\eqref{eq:cstar}, for shells with $20\le h_1\le140$~km and $150\le h_2\le350$~km, and Table~\ref{tab:map} lists selected shells with the orbit that attains the best coverage; among orbits with equal coverage the one with the largest margin above the floor is listed. With a 30-km floor every shell with $h_1\ge50$~km and $h_2\le300$~km can be covered completely within the grid, shells with $h_1=40$~km up to $h_2=210$~km, and shells reaching 350~km with $h_1\ge50$~km to at least 99.5\%. The bottom of the shell is what limits the coverage: below about 40~km the perilune that would reach the lowest cells cannot be kept above the floor over the whole mission, since the forced eccentricity and the slow variation lower it by 10--30~km below its mean. With a 40-km floor the limit moves up by about 10~km, and the 50--200~km shell is still covered to 99.7\%.

\subsection{What the inclination buys}
\label{sec:map_incl}
\begin{figure}[htbp]
\centering
\includegraphics{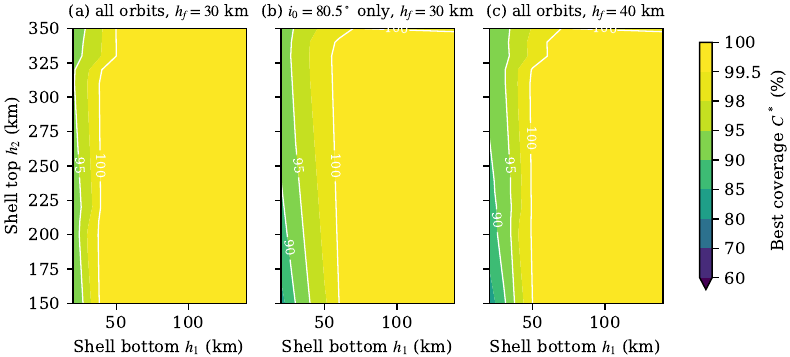}
\caption{Best achievable coverage $C^*(h_1,h_2;h_f)$: (a) all orbits, floor 30~km; (b) orbits at $i_0=80.5^\circ$ only, floor 30~km; (c) all orbits, floor 40~km. White lines: 90\%, 95\% and 100\% contours.}
\label{fig:map}
\end{figure}

Restricting the search to $80.5^\circ$ (Fig.~\ref{fig:map}b) moves the 100\% contour from $h_1\approx40$~km to $h_1\approx55$--60~km. At this inclination the apsides must extend well beyond the shell to make up for the hemispheric asymmetry: the best orbit for the 50--200~km shell is $50\times350$~km with $\psi_0=270^\circ$, which crosses 98.5\% of the cells with a lowest altitude of 36.9~km, whereas at $76.5^\circ$ a $60\times200$~km orbit, whose apsides match the shell, crosses all of them with a larger margin. An inclination near the zero of $\eta_c$ is therefore what allows the orbit to be matched to the shell; elsewhere, complete coverage of a low shell requires an orbit that spends much of its time above it.

Wide shells need more care. At a fixed $76.5^\circ$ the lowest altitude falls rapidly as the apolune is raised: from 37.7--41.3~km for $60\times200$~km to 26.3--30.6~km for $60\times300$~km and 18.1--23.1~km for $60\times350$~km. Part of this loss is the shift of the zero line with altitude: at the semimajor axis of the $60\times300$~km orbit the first-order $\eta_c$ is $-0.0031$ at $\bar i=75.9^\circ$, the mean inclination of an orbit with $i_0=76.5^\circ$ and $\psi_0=180^\circ$, and raising the mean inclination toward the first-order zero recovers 5--13~km (Table~S5). (As in Section~\ref{sec:incl_cov}, the first-order sign is only a proxy; the second-order center of this orbit is positive, $\eta_c^{(2)}=+0.0014$.) The rest is the elongation of the slow contour at larger eccentricity: in the reduced model the eccentricity of the $60\times300$~km orbit at $76.5^\circ$ varies from 0.062 to 0.070, against 0.036--0.039 for the $60\times200$~km orbit. The elongation comes from the zonal terms, not from the Earth: without the Earth the variation is even larger (0.056--0.067), so the Earth partly offsets it. In the doubly averaged problem the zonal contour of this orbit is elongated along $\eta$ (axis ratio $\kappa=0.84$), and the Earth turns it into a smaller elongation along $\xi$ ($\kappa=1.07$), as in Section~\ref{sec:pred_valid}. With the mean inclination near the zero line ($0.8^\circ$ below it), the low-inclination route also gives the best coverage found for shells reaching 350~km: $70\times350$~km at $77.25^\circ$ crosses 99.5\% of the 50--350~km cells with a lowest altitude of 36.2~km, against 98.5\% at $80.5^\circ$. With a 40-km floor the $80.5^\circ$ orbits, whose frozen center is small at this altitude ($\eta_c=0.0049$ for a mean altitude of 205~km), remain the best found for such shells. The larger semimajor axis also slows the apsidal rotation: the net rotation of the slow periapsis over the mission is 325--355$^\circ$ for $\bar h_a=300$--$350$~km at $76.5^\circ$--$77.5^\circ$, so that these orbits do not complete one circulation in three lunar years.

\begin{table}[htbp]
\centering
\footnotesize
\setlength{\tabcolsep}{3pt}
\caption{Best achievable coverage $C^*$ (\%) of selected shells (km), the orbit that attains it and its lowest altitude $h_{\min}$ (km), for floors of 30 and 40~km; last column: $i_0=80.5^\circ$ only, floor 30~km.}
\label{tab:map}
\begin{tabular}{lccccccc}
\toprule
 & \multicolumn{3}{c}{$h_f=30$~km} & \multicolumn{3}{c}{$h_f=40$~km} & $80.5^\circ$ \\
\cmidrule(lr){2-4}\cmidrule(lr){5-7}
Shell & $C^*$ & Orbit & $h_{\min}$ & $C^*$ & Orbit & $h_{\min}$ & $C^*$ \\
\midrule
30--200 & 98.1 & $50\times200$, $76.5^\circ$, $0^\circ$ & 31.3 & 92.2 & $60\times200$, $76.75^\circ$, $180^\circ$ & 41.3 & 93.0 \\
40--200 & 100.0 & $60\times200$, $76^\circ$, $180^\circ$ & 30.8 & 98.0 & $60\times200$, $76.75^\circ$, $180^\circ$ & 41.3 & 96.6 \\
50--200 & 100.0 & $60\times200$, $76.25^\circ$, $0^\circ$ & 38.9 & 99.7 & $60\times230$, $77^\circ$, $180^\circ$ & 41.6 & 98.5 \\
50--250 & 100.0 & $60\times260$, $76.5^\circ$, $0^\circ$ & 35.5 & 99.8 & $70\times300$, $76.5^\circ$, $0^\circ$ & 40.3 & 98.9 \\
50--300 & 100.0 & $60\times300$, $77^\circ$, $0^\circ$ & 35.3 & 99.8 & $70\times300$, $76.5^\circ$, $0^\circ$ & 40.3 & 99.1 \\
50--350 & 99.5 & $70\times350$, $77.25^\circ$, $180^\circ$ & 36.2 & 98.2 & $60\times350$, $80.5^\circ$, $90^\circ$ & 44.8 & 98.5 \\
100--200 & 100.0 & $60\times260$, $80.5^\circ$, $270^\circ$ & 51.6 & 100.0 & $60\times260$, $80.5^\circ$, $270^\circ$ & 51.6 & 100.0 \\
100--350 & 100.0 & $70\times350$, $77.25^\circ$, $180^\circ$ & 36.2 & 99.5 & $60\times350$, $80.5^\circ$, $90^\circ$ & 44.8 & 99.5 \\
\bottomrule
\end{tabular}
\end{table}

\section{Recommended design and verification}
\label{sec:verify}
\subsection{Recommended design}
\label{sec:verify_design}
For the 50--200~km shell with a 30-km floor, Table~\ref{tab:map} lists $60\times200$~km at $76.25^\circ$ with $\psi_0=0^\circ$ as the orbit with the largest margin (38.9~km). We recommend instead an orbit that completes one circulation with margin and is centered in the sampled inclination range, at the cost of 1.2~km of margin:
\begin{equation}
\text{orbit }60\times200~\mathrm{km},\qquad i_0=76.5^\circ,\qquad \psi_0=180^\circ,
\label{eq:design}
\end{equation}
with the mean eccentricity targeted at insertion. In the model it crosses all 330 cells with a lowest altitude of 37.7~km. At the sampled inclinations $76.25^\circ$ and $76.75^\circ$ it keeps 330 and 329 cells with lowest altitudes of 34.5 and 41.3~km, and the net rotation of the slow periapsis is $-370^\circ$ to $-373^\circ$ (Table~\ref{tab:incl}); this is a sampled sensitivity, not a worst case over a continuous interval. In terms of the mission requirements of the previous study \cite{Hsiao2026mech}, the orbit meets R1 in its latitude--altitude form, R2, R3, R4 and R5 (in GMAT: lowest altitude 37.8~km, highest 222.6~km, net rotation of the slow periapsis $-371^\circ$); it does not meet a form of R1 extended to all longitudes, and the wider orbits of Table~\ref{tab:map} whose apolune exceeds 250~km do not meet the preference R3; they are included to show how the method extends to other shells, not as candidates for this mission. The phase $\psi_0=180^\circ$ is preferred to $0^\circ$ because it completes one circulation within the mission with a margin of more than $10^\circ$, whereas $\psi_0=0^\circ$ falls about $5^\circ$ short; its lowest altitude is 3.6~km lower. A lower mean perilune is not recommended: the $50\times200$~km orbit at $76.5^\circ$ also crosses all 330 cells at $\psi_0=0^\circ$, but its lowest altitude, 31.3~km, leaves almost no margin, and at $\psi_0=180^\circ$ it falls to 27.6~km.

\subsection{Gravity-field sensitivity}
\label{sec:verify_grail}
The GRGM1200A field of the Gravity Recovery and Interior Laboratory (GRAIL) mission \cite{Goossens2016,Goossens2020}, taken from the NASA Planetary Geodynamics Data Archive, differs from LP165P by 15--300\% in individual zonal coefficients of degree 10--20. The design was repeated with it, truncated at degree and order~50, in place of LP165P. The lowest altitude of the recommended orbit changes from 37.7 to 36.1~km and that of the $\psi_0=0^\circ$ orbit from 41.3 to 40.0~km; the cells crossed are 330 and 329 with LP165P and 330 and 330 with GRGM1200A. The design is therefore insensitive to the choice between the two fields at the level of 2~km.

\subsection{Full-force verification}
\label{sec:verify_gmat}
Five GMAT runs check the recommended design and its sensitivity cases (Table~\ref{tab:gmat}): W1, the recommended orbit; W2, the same orbit at $\psi_0=0^\circ$; W3 and W4, beyond the sampled $\pm0.25^\circ$ range at $77.0^\circ$ and $76.0^\circ$ ($\pm0.5^\circ$); and W5, the $50\times200$~km orbit at $\psi_0=0^\circ$.
The GMAT results agree with the model to within 0.2~km in the lowest altitude, 1.1~km in the highest altitude (the model is slightly low) and $0.5^\circ$ in the net rotation, and the cell counts are identical in all five runs. The recommended orbit W1 crosses all 330 cells with a lowest altitude of 37.8~km on day 726 and completes $371.5^\circ$ of slow periapsis rotation; W2 confirms that $\psi_0=0^\circ$ falls $4^\circ$ short of one revolution. The runs at $\pm0.5^\circ$ behave as predicted: W3 at $77^\circ$ loses three cells and W4 at $76^\circ$ keeps all cells with a lowest altitude of 30.8~km, only 0.8~km above the floor. W5 confirms that a 50-km mean perilune leaves only 1.2~km above the floor. The W1 run was also checked independently of the per-revolution count: its trajectory was output every 30~s in the Moon-fixed DE405 system, and the crossings of the 22 latitudes were detected directly, with linear interpolation of the altitude between samples. This check also finds all 330 cells crossed, a lowest altitude of 37.76~km on day 726.43 and a highest altitude of 222.59~km half a revolution later; with 60-s sampling the cell count is unchanged and the lowest altitude differs by 0.02~km.

Six additional GMAT runs performed for this study test the model at another inclination and a larger apolune (Table~\ref{tab:vruns}): a $60\times230$~km orbit at $80.5^\circ$ with the mean eccentricity targeted, built as the targeted runs of the previous study, with node labels $\Omega_0$ in steps of $60^\circ$ ($\psi_0\approx\Omega_0+85^\circ$, \cite{Hsiao2026mech}). Like those runs, they were built with $i_0=80.5^\circ$ about the axis fitted to a zonal-only run, not about the spin axis of the epoch; in the previous study this choice gives initial inclinations of $79.9^\circ$--$81.1^\circ$ to the lunar equator of the epoch, depending on $\Omega_0$. The closed-form estimates of Section~\ref{sec:pred} for these runs use the nominal $80.5^\circ$. The model reproduces the lowest altitude within 0.6~km and the cell count within four cells, and all six orbits circulate ($|\Delta\bar\omega|=364$--$382^\circ$) as predicted. A $70\times70$ field raised the lowest altitude of V000 by 1.1~km, so the $50\times50$ field is slightly conservative.

\begin{table}[htbp]
\centering
\small
\caption{Additional GMAT runs of a $60\times230$~km orbit at $80.5^\circ$; model values in parentheses.}
\label{tab:vruns}
\begin{tabular}{lcccc}
\toprule
Run & $h_{\min}$ & $h_{\max}$ & cells & $\Delta\bar\omega$ \\
\midrule
V000 & 41.6 (42.2) & 249.0 (247.4) & 296 (295) & $-382.0$ \\
V060 & 46.8 (47.4) & 243.6 (242.2) & 283 (279) & $-373.5$ \\
V120 & 47.4 (47.4) & 242.8 (242.2) & 285 (283) & $-371.1$ \\
V180 & 51.3 (51.8) & 238.6 (237.8) & 281 (279) & $-376.4$ \\
V240 & 51.1 (51.2) & 239.3 (238.4) & 278 (276) & $-363.7$ \\
V300 & 50.1 (50.1) & 240.3 (239.5) & 279 (277) & $-366.9$ \\
\bottomrule
\end{tabular}
\end{table}

\begin{table}[htbp]
\centering
\small
\caption{Verification runs of the recommended design: model prediction and GMAT result.}
\label{tab:gmat}
\footnotesize\setlength{\tabcolsep}{3pt}
\begin{tabular}{llcccccccc}
\toprule
 & & \multicolumn{4}{c}{Model} & \multicolumn{4}{c}{GMAT} \\
\cmidrule(lr){3-6}\cmidrule(lr){7-10}
Run & Orbit & $h_{\min}$ & $h_{\max}$ & cells & $\Delta\bar\omega$ & $h_{\min}$ & $h_{\max}$ & cells & $\Delta\bar\omega$ \\
\midrule
W1 & $60\times200$, $76.5^\circ$, $\psi_0=180^\circ$ & 37.7 & 221.9 & 330 & $-371.6$ & 37.8 & 222.6 & 330 & $-371.5$ \\
W2 & $60\times200$, $76.5^\circ$, $\psi_0=0^\circ$ & 41.3 & 218.3 & 329 & $-355.9$ & 41.1 & 219.4 & 329 & $-356.0$ \\
W3 & $60\times200$, $77.0^\circ$, $\psi_0=180^\circ$ & 44.6 & 215.0 & 327 & $-374.0$ & 44.5 & 215.9 & 327 & $-373.9$ \\
W4 & $60\times200$, $76.0^\circ$, $\psi_0=180^\circ$ & 30.8 & 228.8 & 330 & $-368.9$ & 30.8 & 229.5 & 330 & $-368.9$ \\
W5 & $50\times200$, $76.5^\circ$, $\psi_0=0^\circ$ & 31.3 & 218.3 & 330 & $-357.2$ & 31.2 & 219.3 & 330 & $-357.2$ \\
\bottomrule
\end{tabular}
\end{table}

\section{Validation of the prediction}
\label{sec:valid}
This section tests the estimates and the prediction of Section~\ref{sec:pred} against the propagated orbits.

\subsection{Screening estimates}
\label{sec:pred_valid}
Figure~\ref{fig:pred} compares the estimates with the 102 propagated orbits of the search and with the eleven GMAT runs W1--W5 and V000--V300. The propagated GMAT values are those of Tables~\ref{tab:vruns} and~\ref{tab:gmat}.
\begin{itemize}
\item \emph{Screening estimate of $h_{\min}$} (Eq.~\ref{eq:pred_low}). It holds in all 102 model runs and all eleven GMAT runs. With $\eta_c$ at the mean inclination, the convention used for both validation sets below, it is conservative by 4.0--19.7~km in the model runs and 2.6--17.2~km in the GMAT runs; for W1 it gives 24.2~km, against 37.8~km in GMAT. Figure~\ref{fig:pred} and the locked blind test keep the original initial-inclination convention (Supplementary Section~S2). The circular-contour estimate of Eq.~\eqref{eq:incl_emod} with the same $A$ failed in 15 of the 102 runs, all with apolunes of 260--350~km at $76$--$77.5^\circ$, where $\kappa=1.07$--1.14 elongates the contour along $\xi$; the ellipse of Eq.~\eqref{eq:pred_ec} removes these failures.
\item \emph{Screening estimate of the coverage}. It holds in all 102 model runs and all eleven GMAT runs. For $i_0\le77^\circ$ it is within ten cells in 41 of 45 runs. At $78$--$80.5^\circ$, with $\eta_c$ at the initial inclination, it overestimates by up to 67 cells, because the forced term does not take every direction at every latitude and, at $78^\circ$, the coverage depends on the insertion phase (255--297 cells), which the bound does not resolve.
\item \emph{Circulation}. The circular-contour test $\bar e_0-2\eta_c>0$, with $\bar e_0=(\bar h_a-\bar h_p)/(2\bar a)$, is met by all 102 runs ($\bar e_0-2\eta_c\ge0.018$ for the 92 circulating and 0--0.0046 for the ten non-circulating runs, all at $80.5^\circ$), so it would misclassify all ten. The sign of the second-order condition of Eq.~\eqref{eq:exact_circ} agrees with propagation in all 102 runs, three of them inside the error band. The predicted rotation $\nu T$ agrees with the propagated $|\Delta\bar\omega|$ within $-6^\circ$ to $+21^\circ$ for $i_0\le80^\circ$ (W1: $366^\circ$ against $371.5^\circ$).
\item \emph{Screening criterion}. All 24 runs that cover the whole 50--200~km shell satisfy Eq.~\eqref{eq:pred_nec}, by at least 19.7~km, so near the zero line the criterion is weak and screens out only strongly asymmetric cases such as those at $80.5^\circ$. The gap is the forced term, which lowers $h_{\min}$ by up to $aA$ but adds to the coverage only at some phases.
\end{itemize}
The bounds also hold for the two high-branch designs of Section~\ref{sec:lon_trade} and with $\eta_c$ evaluated at the mean instead of the initial inclination; the details, and the six $\pm0.25^\circ$ runs, in two of which (designs (a) and (b) at $84.5^\circ$) the mean-inclination bound is exceeded by 1.2 and 1.6~km, are given in Supplementary Section~S2. With the second-order center and mean inclination in Eqs.~\eqref{eq:pred_band} and~\eqref{eq:pred_low}, the lower bound is tighter: the propagated lowest altitude exceeds it by $-0.8$ to $+17.4$~km in the 102 search runs and by $-0.3$ to $+15.8$~km in the nineteen GMAT runs W1--W5, V000--V300 and B1--B8 (W1: 32.6~km against 37.8~km), and the coverage bound exceeds the propagated counts by at most 23 cells (15 in GMAT). The lower estimate is exceeded by up to 0.8~km in four runs at $i_0=76.0^\circ$ with $\psi_0=180^\circ$ (W4 by 0.3~km in GMAT), within the center uncertainty of 0.0013, or 2.4~km in altitude. These estimates are therefore screening estimates of the averaged approximation, not rigorous bounds; we recommend the second-order convention and keep the first-order values because the locked blind test used them. The prediction of Section~\ref{sec:pred_exact} ranks the candidates that pass.

\subsection{Circulation and coverage predictions against propagation}
\label{sec:valid_cov}
\subsubsection{Frozen center}
Over $74^\circ\le \bar i\le86^\circ$ and mean altitudes of 105--230~km, Eq.~\eqref{eq:pred_ec} reproduces the numerically computed $\eta_c$ of Fig.~\ref{fig:chart} with a median error of 0.13~km in $2\eta_c \bar a$, and within $1.4\times10^{-3}$ for mean altitudes of at least 130~km. The largest error, $5\times10^{-3}$, is at 105~km near $80.5^\circ$, where $\eta_c\approx0.029$ is too large for a quadratic-in-$\bar e$ expansion; for the $60\times200$~km orbit at $80.5^\circ$ the first-order problem of Eq.~\eqref{eq:exact_eom}, untruncated in $\bar e$, places the center at $\eta=0.0180$, as in the month average of the reduced model, against 0.0167 from the expansion. The zeros of $\eta_c$ from Eq.~\eqref{eq:pred_ec} agree with the numerical zero line within $0.02^\circ$ at all six altitudes, and the doubly averaged model, with the zonal average untruncated in $\bar e$, confirms the merger of the two zeros between 265 and 270~km. The second-order center places the slow vector of W1 at $(-0.0007,\,+0.0038)$, against $(-0.0007,\,+0.0028)$ propagated; for the $60\times200$~km orbit at $78^\circ$ and $\psi_0=90^\circ$ it gives $(-0.0005,\,0.0178)$, against $(0.0003,\,0.0171)$ propagated and $(0.0003,\,0.0129)$ at first order. Ten further orbits, the resulting error scale of 0.0013 and the source of the shift are given in Supplementary Section~S8.

\subsubsection{Effective zero line}
The two lines bracket the propagated evidence. Every orbit of Tables~\ref{tab:gmat}, S9 and~S5 that covered its shell completely has its mean inclination below the first-order zero for its mean altitude, and every orbit at or above it (W3 and all runs at $80.5^\circ$) lost cells. The 50--200~km designs that covered the shell (W1, W4 and the $50\times200$~km orbit W5) lie between the two lines. The empirical rule of Section~\ref{sec:chart}, a mean inclination slightly below the zero line, thus places the design inclination below the first-order zero, where cells are kept, but not so low that the margin falls below the floor; for the orbits propagated here this was between the first-order and the effective zero, although the effective zero is not itself a coverage boundary. Lying in this interval is not sufficient: W2 and the $70\times350$~km orbits lie there and miss one or two cells.

\subsubsection{Circulation}
In all 102 search runs the center-corrected contour is well defined: every one of 72 rays has a root, the smallest roots form a smooth closed curve (neighbouring radii differ by at most 1.3\% of the mean radius) that passes through the insertion point to a relative accuracy of $6\times10^{-6}$, so the contour is star-shaped about $\boldsymbol c^{(2)}$; on some rays further roots appear at larger $r$, from a separate branch of the level set, and are not used. Its radius toward the origin differs from the circular value by $-0.008$ to $+0.011$. Recomputing the first-order center and $\mathsf M$ at fixed $H$, consistent with the contour, moves the second-order center by at most 0.00047 (median 0.00010), well inside the error scale of 0.0013, and changes no sign of $m_2$; the three runs in the band $|m_2|\lesssim0.0026$ go from 0.0007, 0.0012 and $-0.0024$ to 0.0005, 0.0010 and $-0.0026$.

The sign of $m_2$ agrees with propagation in all 102 search runs; this is a nominal agreement. The 92 circulating runs have $m_2\ge0.0007$; the two smallest values, 0.0007 and 0.0012, belong to the $60\times200$~km orbit at $78^\circ$ with $\psi_0=270^\circ$ and $90^\circ$, which rotate by only $360.4^\circ$ and $363.0^\circ$ over the mission, and all others have $m_2\ge0.0074$. The ten non-circulating runs have $m_2\le-0.0024$. With the first-order center and the circle clearance, the margin is positive, 0.0004--0.0031, for all ten non-circulating runs, so that this test misclassifies every one of them. To separate the geometry from the center, we repeated the test with the first-order center and its own actual contour: it misclassifies six of the ten non-circulating runs, and the margins of all ten lie within $-0.0013$ to $+0.0018$, inside the error scale, whereas with the second-order center they are $-0.0083$ to $-0.0024$. The center correction, not the contour geometry, separates the two groups: they do not circulate because of the order-2 tesseral harmonics. All nineteen GMAT runs W1--W5, V000--V300 and B1--B8 circulate and have $m_2\ge0.0075$. With the center error scale of 0.0013, a clearance $|m_2|\lesssim0.0026$ lies within the uncertainty of the theory; three of the 102 runs fall in this band (0.0007, 0.0012 and $-0.0024$), and such cases are decided by propagation; the 99 others are classified with a clearance above it. All ten non-circulating runs belong to one family, the $50$--$70\times200$~km orbits at $80.5^\circ$, so the test of non-circulation is narrow.

\subsubsection{Rotation over the mission}
For the six zero-line orbits of the blind test (Section~\ref{sec:pred_blind}), the quadrature of Section~\ref{sec:pred_exact} gives $335$--$345^\circ$, against $330$--$358^\circ$ in GMAT: errors of $+1.2^\circ$ to $+4.7^\circ$ at $\psi_0=0^\circ$ and $-10.4^\circ$ to $-13.0^\circ$ at $\psi_0=180^\circ$ (mean $-4.6^\circ$; with $\nabla K$ instead, $-6.7^\circ$), and $+4.0^\circ$ and $+4.8^\circ$ for the two controls at $80.5^\circ$; the closed-form $\nu T$ overestimated the same rotations by 8--13$^\circ$ on average, most of it because $\nu T$ is evaluated over the full $T=1063$~days, whereas the propagated rotation is measured over days 14--1049, 2.6\% or about $9^\circ$ less. Two simplifications can contribute to this phase dependence of about $15^\circ$: the frozen node of Eq.~\eqref{eq:exact_RE}, whereas the node regresses by about $240^\circ$ over the mission, and the node-dependent tesseral terms that the average of Eq.~\eqref{eq:exact_second} removes. For the GMAT rotations themselves, a rerun of the $90\times250$~km orbit with the Earth moved into the lunar equator attributes about a third of the phase dependence to the tilt of the Earth's orbit and the rest to the node-dependent tesseral terms; the split of the quadrature error between the two simplifications has not been tested separately.

\subsubsection{Coverage and lowest altitude}
Table~\ref{tab:cov2} compares this prediction with the propagated results. For the $60\times200$~km orbit the predicted edges of the inclination window, full coverage up to $i_0=76.7^\circ$ at $\psi_0=180^\circ$ and the 30-km floor from $i_0=75.9^\circ$, agree with the model scan of Fig.~S1 within $0.1^\circ$, inside the theory uncertainty of about $0.3^\circ$. Over the 23 orbits of Table~\ref{tab:cov2}, covering five shells, inclinations of $76^\circ$--$80.5^\circ$ and both phases, the predicted cell count equals the propagated one in 19 cases and differs by one or two cells in the other four, and the predicted belt minimum differs from the propagated per-revolution minimum by $-3.1$ to $+2.2$~km (median absolute difference 0.5~km). Without the forced term the slow contour alone undercounts by up to 60 cells (B7: 271 cells). For the wide orbits ($\bar e=0.062$--$0.075$, above the $\bar e\approx0.06$ where the translation property of the forced term fails \cite{Hsiao2026mech}) the forced term is computed at the actual eccentricity and the errors are $-3.0$ to $+0.2$~km. In particular the prediction gives 429 cells for the control B8, against 427 in GMAT, a loss that the bounds of Section~\ref{sec:pred_bounds} did not predict. A wider test covers the 26 runs of Table~\ref{tab:incl} (case list and predictions in Table~S3; they overlap Table~\ref{tab:cov2} in W1--W4, so the two give 49 comparisons, not 49 independent orbits), which include mean inclinations up to about $5^\circ$ above the zero line, all four insertion phases and lowest altitudes down to 30.8~km: the predicted cells agree in 12 runs and within two cells in 20, with a largest difference of five cells, and the predicted belt minimum differs from the propagated per-revolution minimum by $-3.2$ to $+8.5$~km (positive: optimistic). The residuals above 3~km all occur at $\psi_0=90^\circ$ and $270^\circ$, where the prediction is optimistic by up to 8.5~km; at $\psi_0=0^\circ$ and $180^\circ$ they are $-3.2$ to $+2.4$~km. These cases lie $1^\circ$--$5^\circ$ above the zero line, where the propagated slow vector leaves the surrogate contour during the mission; there the contour, not the center, limits the lowest-altitude prediction (Supplementary Section~S3). The locked runs L5 and L6, at these phases near the line, show smaller errors ($-1.2$ and $+2.4$~km, Table~\ref{tab:lock2}). The two edges of the window have different causes. Cells begin to be lost near the first-order zero (W2 and the $70\times350$~km orbits lose one or two cells slightly below it). Below the effective zero, with $\eta_c<0$, the slow vector starts at the smallest eccentricity of its contour, so the theory predicts no loss of cells but a loss of margin: three $60\times200$~km orbits $0.5^\circ$, $1.0^\circ$ and $1.5^\circ$ below the effective zero ($\bar i=74.5^\circ$, $74.0^\circ$, $73.5^\circ$; $i_0=75.1^\circ$, $74.6^\circ$, $74.1^\circ$ at $\psi_0=180^\circ$) cross all 330 cells in the reduced model, as predicted, with lowest altitudes of 19.0, 13.4 and 8.5~km against predicted 20.5, 15.4 and 10.7~km. The lower edge is therefore set by the floor, and its position depends on $h_f$ and the apsides. The margin does not, however, show a kink at the effective zero: between the two zero lines the propagated lowest altitude rises by about 14~km per degree (Table~\ref{tab:incl}), and it flattens only near the first-order zero. The prediction, which reproduces these altitudes, shows why. For the $60\times200$~km orbit at $\psi_0=180^\circ$ the lowest crossing moves from $20^\circ$\,S to $20^\circ$\,N and then to $45^\circ$\,N as the inclination rises, and the forced term is smaller at higher latitude (Supplementary Section~S3). The rise of the margin across the window is therefore set by the latitude of the lowest crossing and by the latitude dependence of the forced term, not by the sign of $\eta_c$ alone. In all propagated orbits, full coverage with the floor respected occurred between (or at the edges of) the effective and the first-order zero, as for L3 and L1 of the second locked test; this is a consequence of the two mechanisms, and it is not sufficient: W2 and the $70\times350$~km orbits lie in this interval and miss cells, and L4 ($50\times200$~km, $\bar i=75.7^\circ$) covers the shell but falls below the floor (per-revolution minimum 24.6~km; belt minimum 24.8~km).

The floor applies to $h_{\min}$, the per-revolution minimum at any latitude, which can lie outside the belt, whereas $\hat h_{\rm belt}$ is taken over the belt latitudes $20^\circ\le|\varphi|\le70^\circ$ only, so $\hat h_{\rm belt}$ does not by itself certify the floor. The two differ by the belt-to-global discrepancy $\delta_{\rm bg}=h_{\rm belt}-h_{\min}\ge0$, which we measured in 108 runs of the reduced model, computing both quantities from the same trajectory (Supplementary Section~S3): $\delta_{\rm bg}=0.0$--1.7~km, median 0.4~km (W1: 38.3 against 37.7~km). The prediction error of $\hat h_{\rm belt}$ and $\delta_{\rm bg}$ are therefore separate; the comparisons of Table~\ref{tab:cov2}, whose propagated values are per-revolution minima, contain both. For the floor we use $\hat h_{\rm belt}-1.7~{\rm km}$ as a screening value, and certify the floor only by propagation of the per-revolution minimum. The allowance of 1.7~km is the largest $\delta_{\rm bg}$ observed in the 108 runs (mean altitudes 122--135~km, initial inclinations $74^\circ$--$85^\circ$); it is sample-derived and untested at higher altitudes, and it covers only the belt-to-global difference, not the prediction error of $\hat h_{\rm belt}$ (up to $+8.5$~km far above the zero line). The inclination it gives is a candidate lower edge, not the safety boundary.

\begin{table}[htbp]
\centering
\scriptsize\setlength{\tabcolsep}{3pt}
\caption{Coverage and lowest altitude predicted from the center-corrected contour and the forced term, against propagation. $\delta N$: predicted minus propagated cells; $\delta h=\hat h_{\rm belt}-h_{\min}$; positive $\delta h$ is optimistic.}
\label{tab:cov2}
\begin{tabular}{llcccccc}
\toprule
Orbit (km, $i_0$, $\psi_0$) & Shell (km) & \multicolumn{3}{c}{Cells} & \multicolumn{3}{c}{Lowest altitude (km)} \\
 & & pred. & prop. & $\delta N$ & $\hat h_{\rm belt}$ & $h_{\min}$ & $\delta h$ \\
\midrule
W4: $60\times200$, $76.0^\circ$, $180^\circ$ & 50--200 & 330 & 330 & $0$ & 31.4 & 30.8 & $+0.6$ \\
W1: $60\times200$, $76.5^\circ$, $180^\circ$ & 50--200 & 330 & 330 & $0$ & 37.3 & 37.8 & $-0.5$ \\
W2: $60\times200$, $76.5^\circ$, $0^\circ$ & 50--200 & 329 & 329 & $0$ & 41.1 & 41.1 & $0.0$ \\
W3: $60\times200$, $77.0^\circ$, $180^\circ$ & 50--200 & 327 & 327 & $0$ & 41.4 & 44.5 & $-3.1$ \\
B1: $90\times250$, $76.68^\circ$, $0^\circ$ & 80--250 & 374 & 374 & $0$ & 66.9 & 67.3 & $-0.4$ \\
B2: $90\times250$, $76.68^\circ$, $180^\circ$ & 80--250 & 374 & 374 & $0$ & 65.1 & 64.2 & $+0.9$ \\
B3: $110\times300$, $77.28^\circ$, $0^\circ$ & 100--300 & 440 & 440 & $0$ & 84.5 & 84.6 & $-0.1$ \\
B4: $110\times300$, $77.28^\circ$, $180^\circ$ & 100--300 & 440 & 440 & $0$ & 83.0 & 81.9 & $+1.1$ \\
B5: $160\times350$, $79.05^\circ$, $0^\circ$ & 150--350 & 440 & 440 & $0$ & 133.1 & 132.6 & $+0.5$ \\
B6: $160\times350$, $79.05^\circ$, $180^\circ$ & 150--350 & 440 & 440 & $0$ & 132.6 & 130.4 & $+2.2$ \\
B7: $90\times250$, $80.5^\circ$, $0^\circ$ & 80--250 & 331 & 333 & $-2$ & 81.3 & 80.9 & $+0.4$ \\
B8: $110\times300$, $80.5^\circ$, $0^\circ$ & 100--300 & 429 & 427 & $+2$ & 97.7 & 97.0 & $+0.7$ \\
$60\times300$, $76^\circ$, $180^\circ$ & 50--300 & 550 & 550 & $0$ & 19.9 & 19.8 & $+0.1$ \\
$60\times300$, $76.5^\circ$, $180^\circ$ & 50--300 & 550 & 550 & $0$ & 26.5 & 26.3 & $+0.2$ \\
$60\times300$, $76.5^\circ$, $0^\circ$ & 50--300 & 550 & 550 & $0$ & 28.4 & 30.6 & $-2.2$ \\
$60\times300$, $77^\circ$, $180^\circ$ & 50--300 & 550 & 550 & $0$ & 31.5 & 32.5 & $-1.0$ \\
$60\times300$, $77^\circ$, $0^\circ$ & 50--300 & 550 & 550 & $0$ & 35.0 & 35.3 & $-0.3$ \\
$60\times350$, $76.5^\circ$, $180^\circ$ & 50--300 & 550 & 550 & $0$ & 18.1 & 18.1 & $0.0$ \\
$60\times350$, $76.5^\circ$, $0^\circ$ & 50--300 & 550 & 550 & $0$ & 20.1 & 23.1 & $-3.0$ \\
$60\times350$, $77.25^\circ$, $180^\circ$ & 50--300 & 550 & 550 & $0$ & 26.6 & 27.2 & $-0.6$ \\
$60\times350$, $77.5^\circ$, $180^\circ$ & 50--300 & 550 & 550 & $0$ & 28.4 & 29.7 & $-1.3$ \\
$70\times350$, $76.5^\circ$, $180^\circ$ & 50--300 & 550 & 549 & $+1$ & 27.9 & 27.9 & $0.0$ \\
$70\times350$, $77.25^\circ$, $180^\circ$ & 50--300 & 549 & 547 & $+2$ & 36.4 & 36.2 & $+0.2$ \\
\bottomrule
\end{tabular}
\end{table}

\subsection{Design procedure}
\label{sec:procedure}
For a new shell $[h_1,h_2]$ with floor $h_f$, the screening estimates and the prediction give a design procedure that avoids a broad propagation search. First, choose trial apsides, $\bar h$ and $\bar e_0$, so that the bands of Eq.~\eqref{eq:pred_band} cover the shell, and the insertion phase $\psi_0$; the inclination edge below depends on both. Second, for these, take the mean inclination between the candidate lower edge, where $\hat h_{\rm belt}-\delta_{\rm bg}$ equals $h_f$, and the first-order zero at the mean altitude of the orbit (the effective zero of Table~\ref{tab:zero2} only marks where $\eta_c^{(2)}$ changes sign, and the interval above it can still violate the floor), convert it to the initial inclination with the second-order mean elements (Eq.~\eqref{eq:ibar} differs from them by up to $0.3^\circ$), and check the coverage and the belt minimum with the prediction of Section~\ref{sec:pred_exact}. Third, check circulation with Eq.~\eqref{eq:exact_circ} and the rotation over the mission by the quadrature of Section~\ref{sec:pred_exact} (error up to about $13^\circ$). Fourth, as a conservative screening pass, evaluate Eq.~\eqref{eq:pred_low} with the second-order center $\eta_c^{(2)}$, the second-order mean inclination $\bar i$ and the forced amplitude $A$ evaluated at $\bar i$ and $\bar a$; for W1 this gives 32.6~km against the 30-km floor (the first-order center at the mean inclination gives 24.2~km). This is not a feasibility condition: the estimate is not a rigorous bound, and a candidate that fails it is passed to propagation or further analysis, not declared infeasible. A candidate is confirmed by one propagation of its per-revolution minimum. If the right-hand side of Eq.~\eqref{eq:pred_nec} lies below $h_f$, the circular-contour screening approximation indicates a conflict between full coverage and the altitude floor. Such a case requires further analysis rather than constituting a rigorous exclusion in the full dynamics. The allowance $\delta_{\rm bg}=1.7$~km is validated only at mean altitudes of 122--135~km; for other shells it is an unvalidated heuristic, and the lower edge must be located by propagating the per-revolution minimum near it. The allowance does not cover the error of $\hat h_{\rm belt}$ itself.

\subsection{Blind test on new shells}
\label{sec:pred_blind}
The validation above uses orbits that were already propagated. To test the procedure as a predictive tool, we applied it to three shells outside the search, 80--250, 100--300 and 150--350~km, and recorded the predictions before any of these orbits was propagated. For each shell the mean apsides were set to $(h_1+10)\times h_2$~km and the inclination to the zero of $\eta_c$ from Eq.~\eqref{eq:pred_ec} at the mean altitude: $76.68^\circ$, $77.28^\circ$ and $79.05^\circ$. These were used as initial inclinations; with $\psi_0=0^\circ$ and $180^\circ$ the mean inclinations are lower, by $0.6^\circ$ according to Eq.~\eqref{eq:ibar} and by $0.3^\circ$--$0.6^\circ$ according to the second-order mean elements of Section~\ref{sec:pred_exact}, a distinction recognized only after the test, so the \emph{zero-line orbits} below lie slightly below the line in $\bar i$. The last two lie outside the inclinations sampled in the search. Each orbit was run with $\psi_0=0^\circ$ and $180^\circ$. As controls, two of the orbits were also run at $80.5^\circ$, off the zero line, with $\psi_0=0^\circ$. Table~S9 compares the predictions with the reduced model and with GMAT runs B1--B8.

All six zero-line orbits cover their shells completely in both the reduced model and GMAT, as the locked point estimate (column ``est.'') gave; the lower bound on $h_{\min}$ holds in all eight runs, by 5--8~km on the zero line, and the reduced model reproduces the GMAT $h_{\min}$ within 0.5~km and the cell counts within 4 cells. The first control behaves as the criterion of Eq.~\eqref{eq:pred_nec} indicates: for the 80--250~km shell at $80.5^\circ$ it requires $h_{\min}\lesssim66.4$~km, the orbit has 80.9~km in GMAT and misses 41 cells. For the 100--300~km shell the criterion is met only marginally (97.4~km against 97.0~km), and the orbit misses 13 cells, a loss that the bounds did not predict and the locked estimate anticipated only in part (435 cells); the coverage prediction of Section~\ref{sec:pred_exact}, derived after the test, gives 429 cells against 427 in GMAT. The zero-line orbits rotate $330$--$358^\circ$ in GMAT, those at $\psi_0=0^\circ$ about $15^\circ$ less than those at $180^\circ$; the errors of the closed-form $\nu T$ and of the quadrature are those of Section~\ref{sec:pred_exact}. The blind orbits, up to $30^\circ$ short of one circulation, still covered their shells because the forced term fills the missing arc, whereas the two controls rotate by $368^\circ$ and $364^\circ$ and miss cells: one full circulation (R4 of the previous study) is neither necessary nor sufficient for full latitude--altitude coverage. The mean inclinations of the zero-line orbits lie between the first-order and the effective zero line of Section~\ref{sec:pred_exact} (for the 150--350~km shell, whose mean altitude of 255~km lies beyond Table~\ref{tab:zero2}, the two zeros are at $79.0^\circ$--$79.1^\circ$ and $77.2^\circ$--$77.4^\circ$). This is why they covered their shells, and why the blind test agrees with the second-order theory, which was derived after it. The blind test itself, locked before that theory, supports the first-order zero-line rule and would also be passed by a looser rule.

The blind test has three limits. The six zero-line orbits have lowest altitudes of 64--133~km in GMAT, far above a 30-km floor, so the floor is not tested; the two controls lie far from the zero line, at $80.5^\circ$, so the test does not show how quickly the coverage degrades within a degree of the line; and the loss of the second control was not predicted by the bounds, although the coverage prediction derived after the test reproduces it. A second locked test addresses these limits for the second-order prediction (Table~\ref{tab:lock2}). Six orbits near both edges of the window and near the floor, at all four insertion phases, were chosen, and their predicted coverage and lowest altitude were written to a file (written 2026-12-23 00:51:42 UTC+8; SHA-256 \texttt{c19d15d7e110ef07}\allowbreak\texttt{b377b259327c243a}\allowbreak\texttt{b3998a7555b48c83}\allowbreak\texttt{d663264b828ab821}) before any of them was propagated. Propagated with the reduced model, they cross the predicted number of cells in five cases and one cell more in the sixth, and their lowest altitudes differ from the prediction by $-1.2$ to $+2.4$~km, including the orbit below the floor (L4: propagated belt minimum 24.8~km against 25.0~km predicted, which rules out the floor; its per-revolution minimum is 24.6~km). The locked file records the predicted cell count and the predicted belt minimum $\hat h_{\rm belt}$ for each orbit, and it is unchanged. The propagated column of Table~\ref{tab:lock2} is the belt minimum from the crossing detection of Section~\ref{sec:covcomp}. Table~S4 lists for L1--L6 the propagated belt and per-revolution minima, which differ by 0.0--0.8~km. After the reduced-model propagation the six orbits were also propagated in GMAT, from the same locked predictions: they cross the predicted number of cells in five cases and one cell more in the sixth, the belt minima differ from the prediction by $-0.5$ to $+2.9$~km, the largest at $\psi_0=270^\circ$ (L6), and L4 falls below the floor in GMAT as well (per-revolution minimum 24.7~km). The reduced model and GMAT give the same cells and belt minima within $-0.1$ to $+0.8$~km.
\begin{table}[htbp]
\centering
\small
\setlength{\tabcolsep}{4pt}
\caption{Second locked test: predictions recorded before propagation, against the reduced model and GMAT. $\delta h=\hat h_{\rm belt}-h_{\rm belt}$; positive $\delta h$ is optimistic. Altitudes in km.}
\label{tab:lock2}
\resizebox{\linewidth}{!}{%
\begin{tabular}{lcccccccccc}
\toprule
 & & & & cells & & \multicolumn{2}{c}{$h_{\rm belt}$} & \multicolumn{2}{c}{$\delta h$} & \\
\cmidrule(lr){7-8}\cmidrule(lr){9-10}
Run & Orbit (km) & $i_0$, $\psi_0$ & $\bar i$ & pred./model/GMAT & $\hat h_{\rm belt}$ & model & GMAT & model & GMAT & $h_{\min}$ \\
\midrule
L1 & $55\times205$ & $76.6^\circ$, $0^\circ$ & $76.3^\circ$ & 330/330/330 & 37.3 & 37.5 & 37.2 & $-0.1$ & $+0.2$ & 36.8 \\
L2 & $55\times205$ & $76.9^\circ$, $0^\circ$ & $76.6^\circ$ & 328/328/328 & 40.6 & 39.9 & 39.4 & $+0.7$ & $+1.2$ & 39.4 \\
L3 & $65\times195$ & $75.6^\circ$, $180^\circ$ & $75.0^\circ$ & 330/330/330 & 31.9 & 31.1 & 31.1 & $+0.8$ & $+0.8$ & 31.1 \\
L4 & $50\times200$ & $76.3^\circ$, $180^\circ$ & $75.7^\circ$ & 330/330/330 & 25.0 & 24.8 & 24.8 & $+0.2$ & $+0.2$ & 24.7 \\
L5 & $60\times210$ & $75.4^\circ$, $90^\circ$ & $76.0^\circ$ & 330/330/330 & 36.7 & 37.9 & 37.2 & $-1.2$ & $-0.5$ & 36.8 \\
L6 & $70\times200$ & $75.6^\circ$, $270^\circ$ & $76.2^\circ$ & 324/325/325 & 50.8 & 48.4 & 47.9 & $+2.4$ & $+2.9$ & 47.1 \\
\bottomrule
\end{tabular}}
\end{table}

\subsection{What the full-force runs verify}
\label{sec:pred_ff}
The zero line is a property of the month-averaged model, and the previous study left the two zero crossings near $76.3^\circ$ and $84.5^\circ$ at a mean altitude of 130~km as predictions of that model \cite{Hsiao2026mech}. The sign change of $\eta_c$ cannot be read off a full-force run directly, because the slow vector of such a run also contains the node-dependent tesseral terms and follows a moving equator. The GMAT runs of this paper therefore test the low-inclination branch through its consequence: with apsides matched to the shell, both hemispheres are covered completely near the line and not far from it. Near the predicted zero at a mean altitude of 125--130~km, W1, W2, W4 and W5, whose mean inclinations of $75.4^\circ$--$76.2^\circ$ (second-order mean elements; $75.4^\circ$--$75.9^\circ$ by Eq.~\eqref{eq:ibar}) lie $0.1^\circ$--$0.9^\circ$ below it, cross all or all but one of the 330 cells with apsides matched to the 50--200~km shell, and W3, at $\bar i=76.4^\circ$ on the zero, loses three cells. Placed with the initial inclination on the zero line predicted for mean altitudes of 170, 205 and 255~km, B1--B6 cover their shells completely, including two inclinations, $77.28^\circ$ and $79.05^\circ$, that lie outside the search. Far from the zero line, at $80.5^\circ$, every GMAT run loses cells: V000--V300 cross 278--296 of 330, B7 and B8 lose 41 and 13 cells, and the twenty runs of the previous study cross 200--261 of 330. This verifies the low-inclination branch and its dependence on altitude, in full force, at the level of the coverage; it does not measure $\eta_c$ itself. The high-inclination branch is tested in Section~\ref{sec:lon_trade}: designs (a) and (b), at $84.25^\circ$ ($\bar i=83.8^\circ$ from the second-order mean elements, $0.7^\circ$ below the high zero) and mean altitudes of 127.5 and 130~km, cross all 330 latitude--altitude cells in GMAT. This supports the high branch at the level of the coverage only: their hemispheric pattern is not that of the circular-contour estimate. The merger of the two branches near 266~km was not tested with full-force propagation.

\begin{figure}[htbp]
\centering
\includegraphics{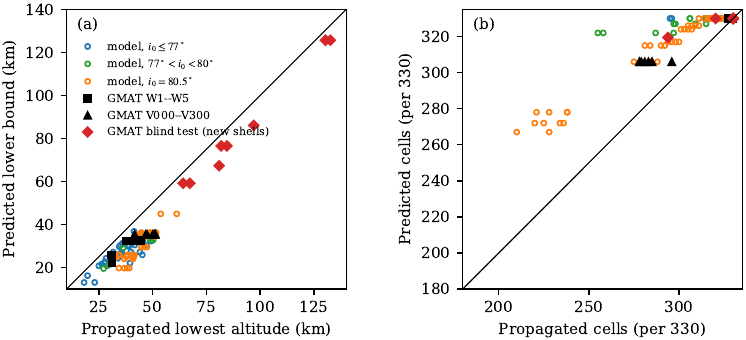}
\caption{First-order screening estimates against propagation: (a) lowest altitude, Eq.~\eqref{eq:pred_low}; (b) number of cells crossed. Open circles: the search runs (reduced model); squares: W1--W5; triangles: V000--V300; diamonds: blind test B1--B8 (GMAT).}
\label{fig:pred}
\end{figure}

\section{Longitude coverage and the design trade-off}
\label{sec:lon}
The coverage of Section~\ref{sec:cells} ignores the longitude of the crossings. A direct check of the recommended orbit W1 showed that this is not harmless, and this section adds the longitude to the design, explains why it cannot be had for free, and states the resulting trade-off.

\subsection{Three-dimensional coverage}
\label{sec:lon_cells}
The cells of Section~\ref{sec:cells} are split into 36 longitude bins of $10^\circ$, giving $22\times15\times36=11{,}880$ cells for the 50--200~km shell. To evaluate them, each revolution of the single-averaged solution is expanded into 360 points, rotated into the Moon-fixed system with the lunar rotation applied within the revolution, and the crossings of the 22 latitudes are detected with linear interpolation of altitude and longitude. The same detection was applied to the 30-s GMAT trajectory of W1. The model gives 10,907 cells against 10,909 in GMAT; the lowest crossing altitude in each latitude--longitude bin agrees within 0.39~km rms (largest difference 1.3~km) and the highest within 0.87~km rms, the model being slightly low as in Table~\ref{tab:gmat}. In this section the model uses the IAU rotation of the Moon instead of the DE405 librations; for W1 the two give initial elements that differ by $0.004^\circ$ in inclination, $0.006^\circ$ in node and $0.04^\circ$ in argument of periapsis. The initial inclinations are therefore referred to different axes: the DE405 spin axis for W1--W5 and B1--B8, the axis fitted to a zonal-only run for V000--V300, and the IAU spin axis for designs (a) and (b) below.

\begin{figure}[htbp]
\centering
\includegraphics[width=\linewidth]{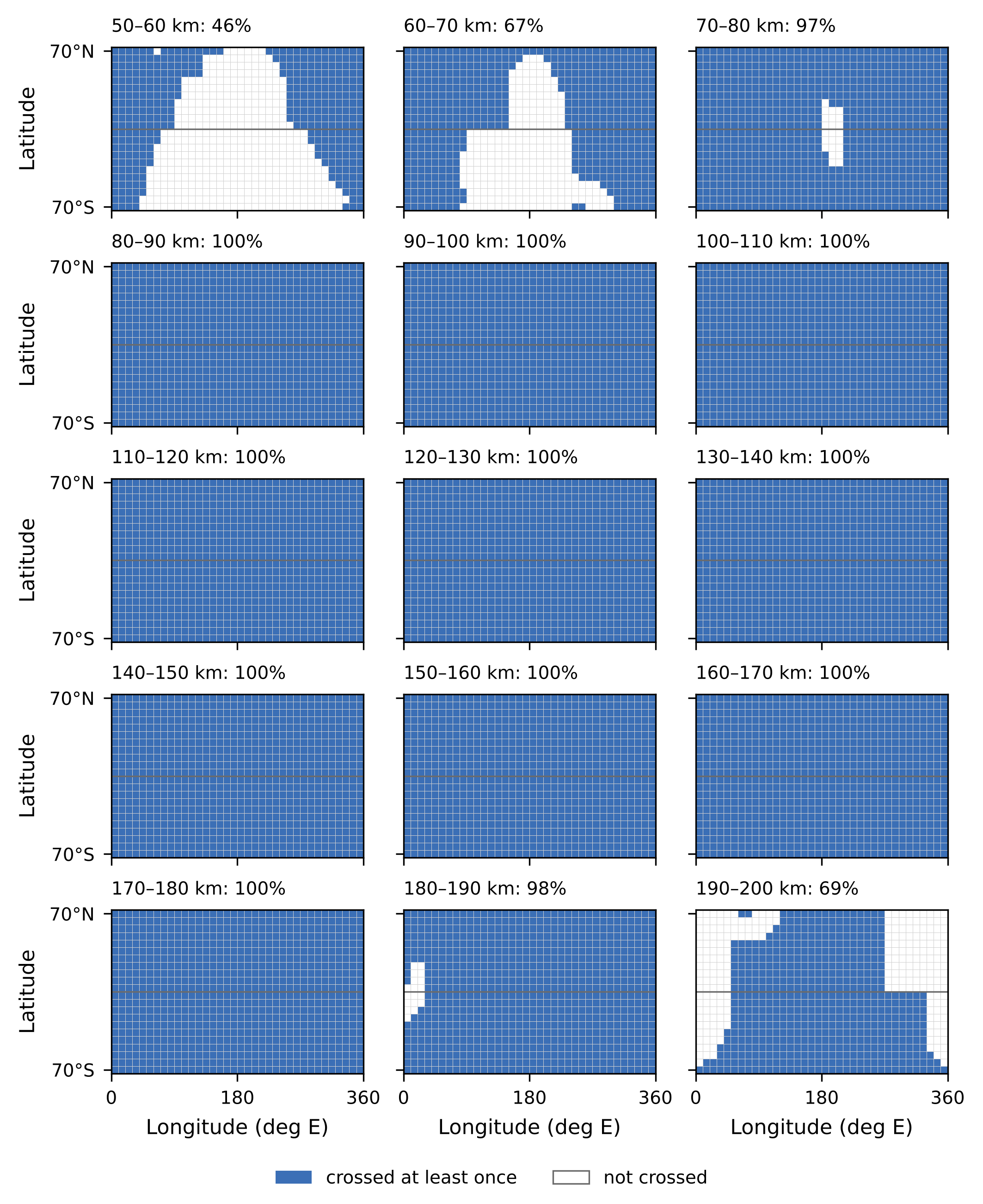}
\caption{Latitude--longitude coverage of the recommended design W1 in each 10-km layer of the 50--200~km shell, from the 30-s GMAT trajectory. Filled: cell crossed at least once during the mission; grey line: boundary between the hemispheres.}
\label{fig:w1layers}
\end{figure}

Figure~\ref{fig:w1layers} shows the coverage of the recommended design W1 layer by layer in GMAT. It crosses 10,909 of the 11,880 cells (91.8\%): every cell from 80 to 180~km at all longitudes, but only 46\% and 67\% of the 50--60 and 60--70~km layers, whose missing cells lie on the far side, between longitudes of about $90^\circ$ and $270^\circ$ and more widely in the south, and 69\% of the 190--200~km layer, whose missing cells lie on the near side. At low and middle latitudes its crossings span roughly 38--184~km near longitude $0^\circ$ and 77--222~km near $180^\circ$--$200^\circ$: the whole orbit is lower on the near side.

\subsection{The near/far offset}
\label{sec:lon_offset}
Let $D$ be the mean lowest crossing altitude at longitudes $150^\circ$--$210^\circ$ minus that at $330^\circ$--$30^\circ$, for $20^\circ\le|\varphi|\le45^\circ$. For W1, $D=34.4$~km, and the highest crossings show the same offset. Propagations with parts of the field removed identify its source: without the tesseral harmonics $D=-0.1$~km, without the Earth $D=34.3$~km, with the tesseral harmonics of order $m=1$ alone $D=34.0$~km, and with those of degree $\le3$ alone $D=21.5$~km. The offset is therefore produced by the order-1 tesseral harmonics, mainly $C_{31}$ and $S_{31}$. In the Moon-fixed system these terms displace the orbit toward the near side; the displacement turns with the Moon, so in the inertial system it is part of the monthly forced eccentricity of Section~\ref{sec:pred_bounds}. It plays for longitude the role that the frozen center plays for the two hemispheres.

Because the offset belongs to the forced term, it follows without propagation: writing the altitude change $-\bar a\,\mathrm{Re}[\delta\varepsilon(\psi)\,e^{-\mathrm i u}]$ from the Fourier series of the forced eccentricity $\delta\varepsilon(\psi)$ at the crossing points and averaging it over the same longitude sectors gives $D$ = 34.6~km at $76.5^\circ$ and 22.5~km at $84^\circ$, against 34.4 and 21.0~km from the propagations. $D$ does not depend on the insertion phase (34.6--34.7~km for $\psi_0=0^\circ$, $90^\circ$, $180^\circ$, $270^\circ$) and decreases slowly with altitude (31.0, 28.4 and 24.9~km for the $90\times250$, $110\times300$ and $160\times350$~km orbits at $76.5^\circ$). It depends mainly on the inclination (Fig.~\ref{fig:lon}a): it peaks at 34.6~km near $76.5^\circ$, falls to 22.5~km at $84^\circ$ and 8.0~km at $88^\circ$, and vanishes at $90^\circ$.

\subsection{Condition for coverage at all longitudes}
\label{sec:lon_cond}
Let $L(\lambda)$ be the lowest altitude at which a given latitude is crossed over the mission in the longitude bin $\lambda$. Every longitude sees the lowest layer only if $\max_\lambda L\le h_1+\Delta h$, and the floor requires $\min_\lambda L\ge h_f$; hence the range $R=\max_\lambda L-\min_\lambda L$ must satisfy $R\le h_1+\Delta h-h_f$. The order-1 tesseral harmonics displace the orbit in the Moon-fixed system by an amount proportional to $\cos(\lambda-\lambda_0)$, a first harmonic in longitude, and $D$ is the peak-to-peak value of this harmonic averaged over two opposite sectors. In GMAT the first harmonic explains 93\% of the longitude variance of $L$ at $20^\circ\le|\varphi|\le45^\circ$ for W1 and 87\% for design (a) of Section~\ref{sec:lon_trade}, and its peak-to-peak value, 34.3 and 21.8~km, agrees with $D$ (34.4 and 20.5~km). Because $D$ is the difference of two sector means of $L$, averaged over the latitudes of the belt, and every sector mean lies between $\min_\lambda L$ and $\max_\lambda L$, $D$ cannot exceed the largest range $R$ of these latitudes, whatever the higher harmonics. Full coverage at all longitudes with the floor respected therefore requires
\begin{equation}
D \le h_1+\Delta h-h_f ,
\label{eq:lon_cond}
\end{equation}
with no assumption on the form of $L$. It is not sufficient: the higher harmonics add to the range, and in GMAT $R$ exceeds $D$ by 4--6~km on average (38.7~km for W1, 26.1~km for design (a)). For the 50--200~km shell with a 30-km floor the right side is 30~km; it grows one to one as the floor is lowered, so with $h_f=25$~km (giving a limit of 35~km) the low branch, with $D=34$--35~km, becomes marginally admissible, and the conclusions below hold for the 30-km floor. Here $D$ is given against the initial inclination at $\psi_0=180^\circ$, which is about $0.6^\circ$ above the mean inclination; $D$ changes by about 1~km over such a shift. On the low-inclination branch of the zero line ($\bar i\approx76.3^\circ$), $D\approx35$~km, so Eq.~\eqref{eq:lon_cond} fails: for W1 directly, with $D=34.4$~km in GMAT, and for the other orbits of this branch through the forced-term prediction of $D$, which agrees with the propagated value within 0.2~km for W1 (1.5~km at $84^\circ$). No orbit there can cover the lowest layer at all longitudes. On the high-inclination branch ($\bar i\approx84.5^\circ$), $D\approx20$~km, so the condition can be met. Equation~\eqref{eq:lon_cond} alone is met above about $81^\circ$ ($D=30$~km at $81.0^\circ$ for the $60\times200$~km orbit), but between $81^\circ$ and $84^\circ$ the frozen center is far from the origin and the low layers of one hemisphere are lost instead: at $82.5^\circ$ ($\psi_0=180^\circ$) the model crosses 273 of the 330 latitude--altitude cells and 7,942 of the 11,880 three-dimensional cells, and none of the 50--60~km cells in the south, although $D=24.8$~km. It is the two conditions together, $D\le h_1+\Delta h-h_f$ and $\eta_c\approx0$, that leave only the high-inclination branch. For the sampled 50--200~km designs, the offset favors the high-inclination branch; Eq.~\eqref{eq:lon_cond} is a necessary condition, not a cell-by-cell criterion. Near-complete three-dimensional coverage was obtained for the two high-branch designs tested, but complete coverage was not demonstrated: design (a) still misses 23 cells. A polar orbit removes the offset, but already at $88^\circ$ the hemispheric offset $|2\bar a\eta_c|$ is about 100~km, and the orbit loses the hemispheric symmetry of Section~\ref{sec:incl}. The two symmetries are thus set by different terms of the field, the odd zonal harmonics and the order-1 tesseral harmonics, and no inclination makes both offsets vanish.

\subsection{The trade-off}
\label{sec:lon_trade}
Table~\ref{tab:lon} compares three designs for the 50--200~km shell, all with $\psi_0=180^\circ$: (c) the recommended orbit W1, and two orbits on the high branch chosen for coverage at all longitudes, (a) $50\times205$~km and (b) $55\times205$~km at $84.25^\circ$. All three cross the 330 latitude--altitude cells. In GMAT, with the same 30-s direct detection as for W1, design (a) raises the three-dimensional coverage from 91.8\% to 99.8\% (11,857 cells; the 23 missing cells are in the 50--60~km layer, all but one on the far side at longitudes $160^\circ$--$210^\circ$), and its near/far offset is 20.5~km against 20.6~km predicted, but its lowest altitude is 30.3~km, only 0.3~km above the floor. The model had given 99.6\% and a lowest crossing altitude of 31.7~km (31.2~km per revolution): on the high branch it overestimates the lowest altitude by about 1.4~km (about 1~km against the per-revolution value, 0.9~km for (a) and 1.0~km for (b); lowest crossing altitudes within 0.96~km rms), against 0.1~km for W1, which is consistent with the steep dependence of the margin on the inclination on this branch. Design (b) reaches 98.5\% in GMAT (11,700 cells; 171 of the 180 missing cells are in the 50--60~km layer, mostly on the far side) with a lowest altitude of 35.1~km, 5.1~km above the floor; the model had given 98.3\% and 36.5~km (36.1~km per revolution), the same bias as for (a). For both designs the near/far offset in GMAT, 20.5 and 20.4~km, equals the predicted one within 0.1~km. Their hemispheric pattern is reversed: at $20^\circ$--$45^\circ$ the south is crossed lower, whereas the circular-contour estimate and the center-corrected contour give the north lower. The center-corrected contour with the forced term nevertheless reproduces the coverage (330 cells) and the lowest altitude of design (b) (34.6~km, against 35.1~km in GMAT). The reversal comes from the drift of the lunar equator, about $1.5^\circ$ over the mission, which on the high branch carries the inclination to the equator of date across the high-inclination zero (Supplementary Section~S10); the averaged theory refers to a fixed equator and does not predict which hemisphere is crossed lower. Both also meet R3 (highest altitudes 225.7 and 225.9~km in GMAT) and R4 (net rotation of the slow periapsis about $-490^\circ$ in the model); (a) meets R2 only by 0.3~km. The price of the high branch is also a much larger sensitivity to the inclination. There the lowest altitude falls by about 20~km per degree of inclination (in GMAT, 34.7 to 24.7~km for (a) and 39.4 to 29.6~km for (b) between $84.0^\circ$ and $84.5^\circ$; 22~km per degree for (a) in the model), against a rise of about 14~km per degree on the low branch; in the model design (a) breaks the floor at $+0.1^\circ$ (29.5~km at $84.35^\circ$, about 28~km after removing the bias of 1.4~km), and an extrapolation of its GMAT margin of 0.3~km with this slope leaves practically no room on the high side. Its initial inclination refers to the IAU axis, which for W1 differs from the DE405 axis by $0.004^\circ$ (about 0.1~km here); this is within the margin, but any realistic insertion error is not, so whether (a) stays above the floor in flight is undetermined. The GMAT sensitivity runs of Table~\ref{tab:lon} confirm this: an initial inclination $0.25^\circ$ higher takes both high-branch designs below the floor, whereas W1 keeps at least 34.3~km over $\pm0.25^\circ$, and all six perturbed orbits still cross the 330 latitude--altitude cells. These discrete perturbations do not determine the threshold inclination or establish a navigation tolerance. With $\psi_0=0^\circ$ the two high-branch designs lose 1.5--2.0 points of three-dimensional coverage and 1.4--1.7~km of margin.

\begin{figure}[!t]
\centering
\includegraphics{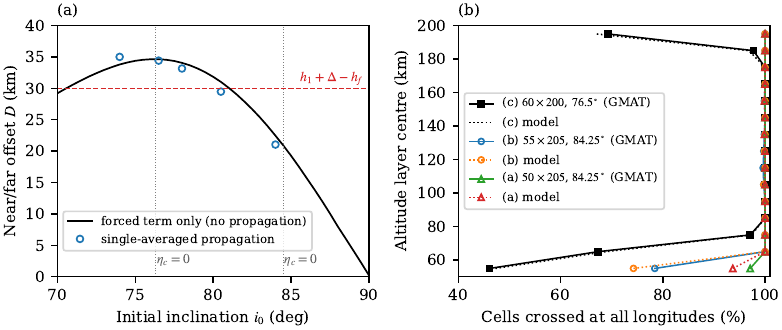}
\caption{Longitude coverage. (a) Near/far offset $D$ of the $60\times200$~km orbit against the inclination, from the forced term and from propagation; dashed line: limit of Eq.~\eqref{eq:lon_cond}; dotted lines: zeros of $\eta_c$. (b) Fraction of the latitude--longitude cells crossed in each 10-km layer for the three designs of Table~\ref{tab:lon}.}
\label{fig:lon}
\end{figure}

No orbit in this family maximizes the hemispheric symmetry, the longitude coverage and the perilune margin together. Improving the longitude coverage moves the design to the high branch, where the margin shrinks and its sensitivity to the inclination grows, and improving the margin moves it back. The choice between (a), (b) and (c) depends on how the mission weighs the lowest layers on the far side against the perilune margin and the insertion accuracy, and it is left to the mission designer; Eqs.~\eqref{eq:pred_zero} and~\eqref{eq:lon_cond} with Fig.~\ref{fig:lon}a give the starting point for other shells within the tested range.

\begin{table}[!t]
\centering
\caption{Three designs for the 50--200~km shell ($\psi_0=180^\circ$), also with the initial inclination changed by $\pm0.25^\circ$; all values from GMAT. Initial inclinations refer to the IAU spin axis for (a) and (b) and to the DE405 spin axis for (c).}
\label{tab:lon}
\small
\resizebox{\linewidth}{!}{%
\begin{tabular}{@{}lccccccc@{}}
\toprule
Design & Orbit (km) & $i_0$ & 2D cells & 3D cells & 50--60 / 190--200~km & $h_{\min}$ (km) & $h_{\min}$ / 3D cells at $i_0\mp0.25^\circ$\\
\midrule
(a) & $50\times205$ & $84.25^\circ$ & 330 & 11,857 (99.8\%) & 97\% / 100\% & 30.3 & 34.7 / 11,615;\ 24.7 / 11,872 \\
(b) & $55\times205$ & $84.25^\circ$ & 330 & 11,700 (98.5\%) & 78\% / 100\% & 35.1 & 39.4 / 11,511;\ 29.6 / 11,831 \\
(c) & $60\times200$ & $76.5^\circ$ & 330 & 10,909 (91.8\%) & 46\% / 69\% & 37.8 & 34.3 / 11,141;\ 41.3 / 10,588 \\
\bottomrule
\end{tabular}}
\end{table}

\section{Discussion}
\label{sec:discussion}
\subsection{A general design rule}
The coverage maps and the design chart reduce to a rule that does not require a full search: choose mean apsides that match the shell, with the perilune high enough above the floor to absorb the forced eccentricity, and a mean inclination between the floor edge and the low-inclination first-order zero $\bar i_z(\bar a)$ at the mean altitude of the orbit (Fig.~\ref{fig:chart}). For the $60\times200$~km orbit at $\psi_0=180^\circ$ the predicted floor edge, $\bar i\approx75.4^\circ$, agrees with $75.35^\circ$, where the propagated $h_{\min}$ reaches 30~km, and both lie above the effective zero of $75.0^\circ$--$75.1^\circ$. Near the zero the hemispheric offset vanishes and an orbit whose apsides match the shell covers it; away from it, the offset $2\eta_c \bar a$ must be absorbed by apsides that extend beyond the shell, at the cost of margin or of a higher bottom of the shell. For the 50--200~km shell this rule gives the recommended design, Eq.~\eqref{eq:design}; for shells reaching 350~km it gives the best coverage found with a 30-km floor. Section~\ref{sec:procedure} turns it into a design procedure; the final orbit should still be checked by one propagation.

\subsection{Sensitivity}
The inclinations sampled at $\pm0.25^\circ$ about the recommended orbit cross all 330 cells in GMAT, with lowest altitudes of 34.3 and 41.3~km (Table~\ref{tab:lon}); at $\pm0.5^\circ$ the coverage falls on the high-inclination side (327 cells at $77^\circ$) and the margin on the low side (30.8~km at $76^\circ$). These are sensitivities at discrete values, not navigation tolerances; the window of Section~\ref{sec:valid_cov} gives the continuous range in the model. At equal mean inclination the four insertion phases cross 329--330 cells, with lowest altitudes that differ by up to about 7~km, so the phase need not be restricted to $0^\circ$ or $180^\circ$ if the initial inclination is set from the mean inclination. Both choices fall on the lunar orbit insertion, which must also target the mean eccentricity; without this targeting the lowest altitude varies by more than 25~km with the node \cite{Hsiao2026mech}.

\subsection{Limitations}
The coverage is counted once per revolution from the conic of the averaged (model) or osculating (GMAT) elements. Longitude enters only through Section~\ref{sec:lon}: the search, the maps and the screening estimates of Sections~\ref{sec:map} and~\ref{sec:pred} use the latitude--altitude cells, and the inclination sensitivity is known only at the sampled values ($\pm0.25^\circ$ in GMAT, Table~\ref{tab:lon}); on the high-inclination branch the reduced model overestimates the lowest altitude by 1.1--2.1~km. Altitudes are measured above $R_{\rm alt}$. The highest lunar terrain, 10.8~km above the 1737.4-km mean radius on the far side near $5^\circ$N, $201^\circ$E \cite{LROChighest}, is about 10~km above this sphere, so the 30-km floor leaves at least about 20~km above any terrain. Insertion and navigation tolerances are outside the scope of this paper, which establishes the trade-off and the screening criteria for nominal trajectories; on the high-inclination branch, where the margin changes by about 20~km per degree of inclination, a navigation analysis would decide whether a design such as (a) is usable. Nor is the maintenance-free design compared with a maintained orbit in $\Delta v$ or science return. The grid is coarse and not a full product, so the maps are lower bounds. The search refers to the 2043 epoch, which fixes the geometry of the Earth perturbation over the mission, and to a mission of three lunar years. Propagated from an epoch three years earlier (2040), the recommended orbit keeps its coverage and margin, but the insertion phase that completes the circulation is reversed (Supplementary Section~S10), so the insertion phase must be chosen for the actual arrival date. The epoch also sets the direction in which the lunar equator drifts relative to the orbit plane during the mission, which on the high-inclination branch decides which hemisphere is crossed lower. The closed-form estimates of Sections~\ref{sec:pred_pot} and~\ref{sec:pred_bounds} do not depend on the epoch; the second-order theory of Section~\ref{sec:pred_exact} does so only weakly, through the tilt and node of the Earth's orbit at the epoch. The design also assumes that $\psi_0$ can be chosen. A transfer that arrives with a given inertial node $\Omega_0$ fixes $\psi_0=\Omega_0-\theta(t_{\rm arr})$ through the arrival time: $\theta$ advances by $360^\circ$ in a sidereal month, so changing $\psi_0$ from $0^\circ$ to $180^\circ$ means shifting the arrival by about 13.7~days, or else changing the node with a plane-change maneuver. Whether the transfer of a given mission can absorb such a shift was not examined here. The second-order shift of the frozen center is a double sum over the order-2 tesseral harmonics of all retained degrees and has no compact closed form; it is computed from the theory and tabulated (Table~S7), and the coverage prediction of Section~\ref{sec:pred_exact} rests on a full-contour envelope assumption: the center-corrected contour is taken as swept completely within the mission. Circulation does not by itself ensure this in a finite mission, as the blind-test orbits that rotated only 330--358$^\circ$ show; for a fixed contour, a partial sweep can only lower the coverage and raise the lowest altitude relative to the prediction. At $\psi_0=90^\circ$ and $270^\circ$ far above the zero line, drift off the surrogate contour can instead lower the lowest altitude below the prediction, by up to 8.5~km. Retrograde inclinations were not explored, and the second zero of $\eta_c$ near $84.5^\circ$ only through the two GMAT designs at $84.25^\circ$ of Section~\ref{sec:lon_trade}.

\section{Conclusions}
\label{sec:concl}
An eccentric low lunar orbit left without maneuvers can sample a prescribed altitude shell over the 20--70$^\circ$ latitude belt in both hemispheres, provided the inclination, the apsides and the insertion phase are chosen together. The design can be made without a broad propagation search; propagation is still needed to confirm the chosen orbit.
\begin{enumerate}
\item The hemispheric balance is set by the frozen center of the slow eccentricity vector, which reaches the origin on a zero line given by the odd zonal terms alone.
\item The order-2 tesseral harmonics shift the frozen center at second order and lower the zero line; with this shift the circulation, coverage and lowest altitude are predicted without propagation.
\item Screening estimates give a design procedure that replaces a broad propagation search by one confirming propagation.
\item For example, for the 50--200~km shell with a 30-km floor at the 2043 epoch, the recommended orbit, $60\times200$~km at $76.5^\circ$ with $\psi_0=180^\circ$, crosses all 330 cells in GMAT with a lowest altitude of 37.8~km. Other results can be found in Sections~\ref{sec:map} and~\ref{sec:verify}.
\item Coverage at all longitudes requires a small near/far offset, which for this shell only the high-inclination branch provides; hemispheric symmetry, longitude coverage and perilune margin cannot be maximized together.
\end{enumerate}
The paper provides analytical prediction and numerical verification of nominal trajectories; it does not demonstrate a navigation tolerance or prove complete coverage at all longitudes.

\section*{Acknowledgements}
This work was supported by the Taiwan Space Agency (TASA) under Project TASA-S-1140041. The authors thank Sheng-Hung Chen, You-Jun Jian, Yu-Chuan Lai and Chung-Yi Liao (listed in alphabetical order of surname), undergraduate students of the Department of Aerospace Engineering, Tamkang University, for carrying out the GMAT simulations.

\section*{Declaration of competing interest}
The authors have no competing interests to declare that are relevant to the content of this article.

\section*{Author contributions}
\textbf{Fu-Yuen Hsiao:} Conceptualization, Methodology, Formal analysis, Writing -- original draft, Writing -- review \& editing, \linebreak[2]Supervision, Project administration, Funding acquisition.
\textbf{Kaiti Wang:} Conceptualization (science requirements), Investigation (whistler-wave analysis, coverage requirement), Writing -- review \& editing.
\textbf{Wei-Cheng Chou:} Software, Validation (GMAT verification runs), Investigation, Writing -- review \& editing.

\section*{Data availability}
The GMAT input scripts with the full-precision initial states, the processed GMAT results, the single-averaged model, the closed-form prediction scripts, the predictions recorded before the blind test, and the scripts that produce the tables and figures of this paper are available from the corresponding author on reasonable request and will be deposited in a public repository upon acceptance; the two files of recorded predictions below are included as ancillary files of this arXiv version. The blind-test predictions were written to the file \texttt{blind\_predictions\_}\allowbreak\texttt{LOCKED\_1446.json}, which records its own writing time, 2026-11-25 14:44:20 (UTC+8), before any of the blind-test orbits was propagated (the suffix of the file name is not a time stamp); the SHA-256 digest of this file, \texttt{c347859c2b138644}\allowbreak\texttt{00284eb7fd0674ef}\allowbreak\texttt{77ef692a6136f6a7}\allowbreak\texttt{90f856009bff07fd}, allows later changes to it to be detected. The predictions of the second locked test were written to \texttt{LOCKED\_test2.json}, with the writing time and SHA-256 digest given in Section~\ref{sec:pred_blind}. Both time stamps are written by the authors' own scripts; a third-party time stamp would be stronger evidence, and is planned for any further locked test.

\section*{Declaration of generative AI and AI-assisted technologies in the manuscript preparation process}
During the preparation of this work the authors used the following tools. Claude (Anthropic; mainly Claude Opus~5.5, accessed through the claude.ai interface, October 2026--January 2027) was used to draft and edit the text, to develop and check analytical derivations, to write and run the analysis code (single-averaged model, closed-form prediction, coverage search and figure scripts) and to generate the GMAT input scripts from initial conditions specified by the authors.  Gemini (Google) and Perplexity (Perplexity AI) were used to review the draft manuscript, including the literature positioning and the references. The derivations were checked by the authors, the numerical results were verified against independent full-force GMAT propagations, and the bibliographic data of the references with a DOI were checked against the Crossref records. The GMAT propagations use the standard GMAT force models and do not depend on the model code; they were run by the authors and serve as the independent reference. The formulation of the problem, the choice of models, the interpretation of the results and the conclusions are those of the authors. After using these tools, the authors reviewed and edited the content as needed and take full responsibility for the content of the published article.

\bibliographystyle{elsarticle-num}
\bibliography{my_bib_arxiv}

\appendix
\section*{Supplementary material}
\label{app:esm}
The supplementary material referred to in the text is reproduced here; section, table and figure numbers with the prefix S refer to it, and those without it to the main text.

\subsection*{S1\quad Initial states of the GMAT runs}
Table~S1 lists the initial Cartesian states of the verification runs W1--W5 (Section~\ref{sec:verify}), the additional runs V000--V300 (Section~\ref{sec:verify_gmat}), the blind-test runs B1--B8 (Section~\ref{sec:pred_blind}), the high-branch designs (a) and (b) (Section~\ref{sec:lon_trade}), the second locked test L1--L6 (Table~\ref{tab:lock2} of the main text), and the six runs with the initial inclination changed by $\pm0.25^\circ$ for W1, (a) and (b) (Table~\ref{tab:lon} of the main text) at 2043-09-10 00:00:00 UTC (GMAT UTC modified Julian date 37502.5) in the GMAT \texttt{luna} frame (origin at the Moon, axes of the lunar equator at J2000), in km and km/s. The values are rounded to 0.1~m and 0.1~mm/s; the runs use the full-precision values of the GMAT scripts. The mean elements of the runs are: W1, $60\times200$~km, $i_0=76.5^\circ$, $\psi_0=180^\circ$; W2, as W1 with $\psi_0=0^\circ$; W3 and W4, as W1 with $i_0=77.0^\circ$ and $76.0^\circ$; W5, $50\times200$~km, $76.5^\circ$, $\psi_0=0^\circ$; V000--V300, $60\times230$~km, $i_0=80.5^\circ$ about the axis fitted to a zonal-only run, node labels $\Omega_0=0^\circ$--$300^\circ$ (Section~\ref{sec:verify_gmat}); B1--B8 as listed in Table~S9, in the order of its rows; (a), $50\times205$~km, and (b), $55\times205$~km, both at $i_0=84.25^\circ$ and $\psi_0=180^\circ$, with the inclination and the node referred to the IAU rotation model of the Moon instead of DE405 (Section~\ref{sec:lon_cells}). The $\psi_0=0^\circ$ variants of (a) and (b) mentioned in Section~\ref{sec:lon_trade} were propagated with the reduced model only. The six $\pm0.25^\circ$ runs are referred to the IAU spin axis, including those of W1, whose nominal state above is referred to the DE405 spin axis.

\begin{table}[htbp]
\centering
\footnotesize
\setlength{\tabcolsep}{4pt}
\caption*{Table S1\quad Initial Cartesian states in the GMAT \texttt{luna} frame at 2043-09-10 00:00:00 UTC (rounded).}
\begin{tabular}{lrrrrrr}
\toprule
Run & $X$ (km) & $Y$ (km) & $Z$ (km) & $V_X$ (km/s) & $V_Y$ (km/s) & $V_Z$ (km/s) \\
\midrule
W1 & 632.1450 & 362.3881 & 1641.3739 & 0.6179984 & 1.4625335 & -0.5609139 \\
W2 & -123.7301 & 656.6228 & 1667.7963 & -0.8191877 & -1.3878519 & 0.4856331 \\
W3 & 618.2719 & 366.9262 & 1645.6179 & 0.6225714 & 1.4610887 & -0.5596865 \\
W4 & 645.5433 & 356.8204 & 1637.4185 & 0.6137985 & 1.4642028 & -0.5610605 \\
W5 & -134.7319 & 633.1005 & 1665.3298 & -0.8209236 & -1.4017561 & 0.4664829 \\
V000 & -174.5792 & -120.1674 & 1787.3600 & 1.4221846 & -0.9030353 & 0.0781983 \\
V060 & 581.1814 & 37.0107 & 1705.3613 & 1.3967947 & 0.8019497 & -0.4934273 \\
V120 & 355.7412 & 397.0668 & 1713.1003 & 0.0008357 & 1.6479128 & -0.3821310 \\
V180 & 261.0901 & 304.5232 & 1748.1840 & -1.4256877 & 0.9097722 & 0.0544486 \\
V240 & 16.9440 & 399.2769 & 1744.2897 & -1.4998228 & -0.7681951 & 0.1904130 \\
V300 & -215.9654 & 583.6048 & 1691.5838 & -0.1206540 & -1.5927137 & 0.5340902 \\
B1 & -167.2356 & 585.8016 & 1722.8826 & -0.8058175 & -1.4092947 & 0.4009593 \\
B2 & 595.7243 & 272.7388 & 1705.2645 & 0.6500606 & 1.4702983 & -0.4622534 \\
B3 & -194.2870 & 509.8538 & 1765.4754 & -0.7935258 & -1.4308228 & 0.3258832 \\
B4 & 545.3296 & 194.0450 & 1754.4211 & 0.6803508 & 1.4768188 & -0.3748157 \\
B5 & -173.4847 & 453.1099 & 1834.9799 & -0.7719067 & -1.4256404 & 0.2790536 \\
B6 & 486.8996 & 176.0589 & 1825.8895 & 0.6915004 & 1.4570099 & -0.3248887 \\
B7 & -90.7316 & 482.2542 & 1760.1518 & -0.7842908 & -1.4343069 & 0.3525494 \\
B8 & -124.0220 & 428.1553 & 1793.1071 & -0.7788313 & -1.4464113 & 0.2915032 \\
L1 & -136.0951 & 627.4797 & 1672.7805 & -0.8189072 & -1.4022521 & 0.4593761 \\
L2 & -129.6999 & 620.8372 & 1675.7308 & -0.8169182 & -1.4042163 & 0.4570159 \\
L3 & 671.9973 & 387.7584 & 1624.9904 & 0.5951167 & 1.4542520 & -0.5931206 \\
L4 & 622.4934 & 331.5252 & 1640.7864 & 0.6289571 & 1.4748635 & -0.5366184 \\
L5 & -99.1348 & -362.2088 & 1756.9566 & 1.5063592 & -0.7523878 & -0.0701149 \\
L6 & 391.9471 & 395.3758 & 1715.8256 & -1.4668910 & 0.8024217 & 0.1501816 \\
(a) & 330.6507 & 265.4945 & 1736.2587 & 0.7258687 & 1.4825929 & -0.3649394 \\
(b) & 334.7178 & 272.6553 & 1739.5346 & 0.7230845 & 1.4784860 & -0.3708730 \\
W1 $-0.25^\circ$ & 638.2960 & 358.7769 & 1639.8060 & 0.6161399 & 1.4636244 & -0.5600627 \\
W1 $+0.25^\circ$ & 624.6640 & 363.8372 & 1643.8998 & 0.6205258 & 1.4620636 & -0.5593852 \\
(a) $-0.25^\circ$ & 342.0746 & 271.4848 & 1733.0395 & 0.7228442 & 1.4816905 & -0.3747884 \\
(a) $+0.25^\circ$ & 319.0856 & 259.2770 & 1739.4354 & 0.7288321 & 1.4835165 & -0.3548287 \\
(b) $-0.25^\circ$ & 346.2612 & 278.8653 & 1736.2097 & 0.7199795 & 1.4775283 & -0.3809058 \\
(b) $+0.25^\circ$ & 323.0306 & 266.2153 & 1742.8156 & 0.7261267 & 1.4794646 & -0.3605759 \\
\bottomrule
\end{tabular}
\end{table}

\subsection*{S2\quad Validation of the screening estimates: further cases}
The two high-branch designs (a) and (b) of Section~\ref{sec:lon_trade}, propagated after this validation set was assembled, also satisfy both bounds (lower bound 22.0 and 27.3~km against 30.3 and 35.1~km in GMAT). In these comparisons $\eta_c$ is evaluated at the initial inclination, as in the blind test; with $\bar i$ from Eq.~\eqref{eq:ibar} the bounds still hold in all 112 model and 21 GMAT runs, the lower bound by 4.0--19.7~km and 2.6--17.2~km, and the coverage bound by 0--59 cells. In the six $\pm0.25^\circ$ runs of Table~\ref{tab:lon} of the main text, outside this set, the mean-inclination bound is exceeded in two, designs (a) and (b) at $+0.25^\circ$ ($84.5^\circ$), by 1.2 and 1.6~km (GMAT 24.7 and 29.6~km against 25.9 and 31.2~km); in the other four it holds by 6.2--14.1~km, because on the high branch the lowest altitude falls by about 20~km per degree of inclination and the bound by only about 4~km; there the bound is a screening estimate rather than a guarantee. With the initial-inclination convention, used in Fig.~\ref{fig:pred} and the locked blind test, the margins of the lower bound are 3.5--19.5~km in the 102 model runs, 4.9--11.8~km for W1--W5 and 6.2--15.8~km for V000--V300 (32.3~km for W1). The bounds are loose and screen candidates; the prediction of Section~\ref{sec:pred_exact} ranks them.

\subsection*{S3\quad Extended test of the coverage prediction}
The 26 runs of Table~\ref{tab:incl} of the main text ($60\times200$~km orbit, 50--200~km shell, reduced model with LP165P $50\times50$, the Earth and the IAU rotation, three lunar years; insertion at $\bar\omega_0=90^\circ$ with the mean eccentricity targeted), with the second-order prediction of Section~\ref{sec:pred_exact} of the main text. $\bar i$: second-order mean inclination; $\delta N$, $\delta h$: predicted minus propagated cells and lowest altitude (positive $\delta h$: optimistic). The predicted lowest altitude is the minimum over the 20--70$^\circ$ belt; the propagated value is the per-revolution minimum.
\begin{table}[htbp]
\centering\scriptsize\setlength{\tabcolsep}{3pt}
\caption*{Table S3\quad Extended test (26 runs).}
\begin{tabular}{lccccccccc}
\toprule
Case & $i_0$ & $\psi_0$ & $\bar i$ & cells pred. & prop. & $\delta N$ & $h_{\min}$ pred. & prop. & $\delta h$ \\
\midrule
X01 & $76^\circ$ & $0^\circ$ & $75.72^\circ$ & 330 & 330 & $0$ & 33.4 & 36.1 & $-2.7$ \\
X02 & $76.25^\circ$ & $0^\circ$ & $75.97^\circ$ & 330 & 330 & $0$ & 37.1 & 38.9 & $-1.8$ \\
X03 & $76.5^\circ$ & $0^\circ$ & $76.22^\circ$ & 329 & 329 & $0$ & 41.1 & 41.3 & $-0.2$ \\
X04 & $76.75^\circ$ & $0^\circ$ & $76.47^\circ$ & 328 & 327 & $+1$ & 44.4 & 43.7 & $+0.7$ \\
X05 & $77^\circ$ & $0^\circ$ & $76.72^\circ$ & 323 & 321 & $+2$ & 46.6 & 45.5 & $+1.1$ \\
X06 & $78^\circ$ & $0^\circ$ & $77.72^\circ$ & 287 & 287 & $0$ & 50.2 & 50.2 & $+0.0$ \\
X07 & $80.5^\circ$ & $0^\circ$ & $80.22^\circ$ & 218 & 220 & $-2$ & 51.5 & 51.1 & $+0.4$ \\
X08 & $75.29^\circ$ & $90^\circ$ & $75.92^\circ$ & 330 & 330 & $0$ & 36.0 & 36.9 & $-0.9$ \\
X09 & $76^\circ$ & $90^\circ$ & $76.63^\circ$ & 326 & 327 & $-1$ & 44.4 & 45.2 & $-0.8$ \\
X10 & $76.5^\circ$ & $90^\circ$ & $77.13^\circ$ & 312 & 315 & $-3$ & 48.9 & 49.3 & $-0.4$ \\
X11 & $77^\circ$ & $90^\circ$ & $77.63^\circ$ & 293 & 296 & $-3$ & 50.6 & 49.9 & $+0.7$ \\
X12 & $78^\circ$ & $90^\circ$ & $78.63^\circ$ & 254 & 255 & $-1$ & 51.0 & 50.2 & $+0.8$ \\
X13 & $80.5^\circ$ & $90^\circ$ & $81.13^\circ$ & 239 & 236 & $+3$ & 51.4 & 42.9 & $+8.5$ \\
X14 & $76^\circ$ & $180^\circ$ & $75.39^\circ$ & 330 & 330 & $0$ & 31.4 & 30.8 & $+0.6$ \\
X15 & $76.25^\circ$ & $180^\circ$ & $75.65^\circ$ & 330 & 330 & $0$ & 34.7 & 34.5 & $+0.2$ \\
X16 & $76.5^\circ$ & $180^\circ$ & $75.90^\circ$ & 330 & 330 & $0$ & 37.3 & 37.7 & $-0.4$ \\
X17 & $76.75^\circ$ & $180^\circ$ & $76.15^\circ$ & 329 & 329 & $0$ & 39.3 & 41.3 & $-2.0$ \\
X18 & $77^\circ$ & $180^\circ$ & $76.41^\circ$ & 327 & 327 & $0$ & 41.4 & 44.6 & $-3.2$ \\
X19 & $78^\circ$ & $180^\circ$ & $77.42^\circ$ & 299 & 297 & $+2$ & 48.5 & 48.8 & $-0.3$ \\
X20 & $80.5^\circ$ & $180^\circ$ & $79.97^\circ$ & 225 & 225 & $0$ & 50.0 & 47.6 & $+2.4$ \\
X21 & $75.29^\circ$ & $270^\circ$ & $75.84^\circ$ & 330 & 330 & $0$ & 37.8 & 34.6 & $+3.2$ \\
X22 & $76^\circ$ & $270^\circ$ & $76.55^\circ$ & 325 & 327 & $-2$ & 44.0 & 40.3 & $+3.7$ \\
X23 & $76.5^\circ$ & $270^\circ$ & $77.05^\circ$ & 310 & 314 & $-4$ & 47.9 & 42.3 & $+5.6$ \\
X24 & $77^\circ$ & $270^\circ$ & $77.55^\circ$ & 292 & 295 & $-3$ & 49.8 & 42.2 & $+7.6$ \\
X25 & $78^\circ$ & $270^\circ$ & $78.55^\circ$ & 253 & 258 & $-5$ & 50.2 & 42.9 & $+7.3$ \\
X26 & $80.5^\circ$ & $270^\circ$ & $81.05^\circ$ & 232 & 234 & $-2$ & 50.5 & 50.9 & $-0.4$ \\
\bottomrule
\end{tabular}
\end{table}

\subsubsection*{Residuals at $\psi_0=90^\circ$ and $270^\circ$}
The cases of Table~S3 with residuals above 3~km, all at $\psi_0=90^\circ$ and $270^\circ$, lie $1^\circ$--$5^\circ$ above the zero line. Propagating two of them shows that the cause is not the center. The second-order center is too small, by 0.0012 in $\eta$ for $i_0=77^\circ$ at $\psi_0=270^\circ$ (0.0128 against 0.0140) and by about 0.0025 for $80.5^\circ$ at $\psi_0=90^\circ$, an orbit that does not circulate and whose center is fitted to an arc; but replacing it by the propagated value changes the predicted belt minimum by only $+0.1$ and $+0.2$~km. The sign is as expected: for $0<\eta_c<\bar e_0$ the contour has its largest eccentricity, $\bar e_0$, at the insertion point, and for a fixed insertion point a larger $\eta_c$ lowers $\bar e$ elsewhere on it. Instead, the propagated slow vector leaves the contour: its eccentricity, filtered over a sidereal month, grows from the insertion value to 0.0418 and 0.0412 near $\bar\omega=90^\circ$, against the contour maximum $\bar e_0=0.0375$. The excess, 0.0043 and 0.0037 in $\bar e$ or 8.1 and 6.9~km in $ae$, accounts for all of the residual of 7.6~km and most of the residual of 8.5~km: evaluating the conic altitude of the propagated slow vector at each belt row and adding the predicted forced extreme of that row gives a belt minimum of 42.4 and 44.7~km, at $70^\circ$N in both, against 42.2 and 42.9~km propagated. About 1.8~km of the second residual remains unexplained. The contour thus changes during the mission at these phases, which the frozen-parameter surrogate does not follow; the frozen node and the terms removed by the average are candidates, and we have not separated them. Far above the zero line, therefore, the surrogate contour, not the center, limits the lowest-altitude prediction; the locked runs L5 and L6, at $\psi_0=90^\circ$ and $270^\circ$ near the line, show smaller errors ($-1.2$ and $+2.4$~km, Table~\ref{tab:lock2}).

\subsubsection*{Belt-to-global discrepancy}
The discrepancy $\delta_{\rm bg}$ of Section~\ref{sec:valid_cov} was computed from the same reduced-model trajectory for both quantities (mean elements every 0.5~d, interpolated to steps of 0.0876~d; the perilune radius $\bar a(1-\bar e)$ for $h_{\min}$, and for $h_{\rm belt}$ the conic evaluated on a grid of true anomaly with linear interpolation to the latitude of each crossing; altitude above $R_{\rm alt}$ for both).

\subsubsection*{Latitude of the lowest crossing}
For the $60\times200$~km orbit at $\psi_0=180^\circ$, the lowest crossing lies at $20^\circ$\,S for $\bar i\le75.4^\circ$, where the forced part is $-27$~km and the slow part rises from 47.6 to 58.5~km between $\bar i=74.5^\circ$ and $75.4^\circ$, with the hemispheric offset of the slow vector; from $\bar i=75.9^\circ$ it lies at $20^\circ$\,N, where the forced part is $-21$~km and the slow part rises from 58.6 to 66.1~km up to $\bar i=76.8^\circ$; at $77.4^\circ$ it moves to $45^\circ$\,N, where the forced part is $-15$~km, and the lowest altitude levels off at 48.5~km. The slow perilune altitude in the north does level off, at 57--59~km, close to $\bar a(1-\bar e_0)-R_{\rm alt}=59.8$~km, but only from $\bar i\approx75.9^\circ$: just above the effective zero the contour, elongated along $\xi$ ($\kappa=1.04$--1.07), reaches eccentricities above $\bar e_0$ near $\bar\omega=0^\circ$ and $180^\circ$.

\subsection*{S4\quad Second locked test: belt and per-revolution minima}
The locked file of the second test (main text, Table~\ref{tab:lock2}) records, for each orbit, the predicted cell count and the predicted belt minimum $\hat h_{\rm belt}$ (lowest predicted crossing altitude at latitudes $20^\circ$--$70^\circ$ in either hemisphere); it was not modified after propagation. The propagated column of Table~\ref{tab:lock2} is the belt minimum $h_{\rm belt}$ from crossing detection in the reduced-model trajectory; earlier versions of the manuscript labeled the same numbers $h_{\min}$. The per-revolution minimum $h_{\min}=\min[a(1-e)]-R_M$ of the same trajectory (sampled every 0.0876~day; presented above $R_{\rm alt}$, as all altitudes) is given for comparison; the last two columns give the same quantities from the GMAT runs, computed from the Moon-fixed positions reported every 30~s.
\begin{table}[htbp]
\centering
\small
\caption*{Table S4\quad Second locked test: predicted and propagated lowest altitudes (km), reduced model and GMAT.}
\resizebox{\linewidth}{!}{%
\begin{tabular}{lcccccc}
\toprule
Run & $\hat h_{\rm belt}$ (locked) & $h_{\rm belt}$ (prop.) & $h_{\min}$ (prop.) & $\delta_{\rm bg}=h_{\rm belt}-h_{\min}$ & $h_{\rm belt}$ (GMAT) & $h_{\min}$ (GMAT) \\
\midrule
L1 & 37.3 & 37.5 & 37.2 & 0.3 & 37.2 & 36.8 \\
L2 & 40.6 & 39.9 & 39.9 & 0.0 & 39.4 & 39.4 \\
L3 & 31.9 & 31.1 & 31.0 & 0.1 & 31.1 & 31.1 \\
L4 & 25.0 & 24.8 & 24.6 & 0.1 & 24.8 & 24.7 \\
L5 & 36.7 & 37.9 & 37.6 & 0.3 & 37.2 & 36.8 \\
L6 & 50.8 & 48.4 & 47.6 & 0.8 & 47.9 & 47.1 \\
\bottomrule
\end{tabular}}
\end{table}

\subsection*{S5\quad Model scan and test of the design rule}
Figure~S1 and Table~S5 support the design rule of Section~\ref{sec:chart} of the main text.
\begin{figure}[htbp]
\centering
\includegraphics[width=\linewidth]{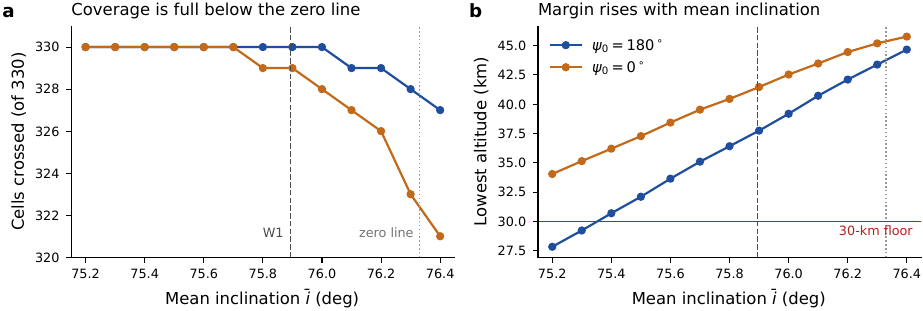}
\caption*{Figure S1\quad Model scan of the $60\times200$~km orbit against the mean inclination ($0.1^\circ$ steps, initial inclination $\bar i+0.606^\circ$): (a) latitude--altitude cells of the 50--200~km shell crossed (direct crossing detection), (b) lowest per-revolution altitude, for $\psi_0=0^\circ$ and $180^\circ$. Dashed: W1; dotted: zero of $\eta_c$ at a mean altitude of 130~km. Reduced model with LP165P $50\times50$, the Earth and the IAU rotation, three lunar years.}
\end{figure}

\begin{table}[htbp]
\centering
\small
\caption*{Table S5\quad Test of the design rule: lowest altitude (km) and cells crossed in the 50--300~km shell (of 550) for wide orbits at initial inclinations $i_0$ approaching the low-inclination zero $\bar i_z$ of $\eta_c$ for their mean altitude; $\bar i=i_0-0.606^\circ$ is the mean inclination (Eq.~\ref{eq:ibar}), below $\bar i_z$ in all cases; model, $\psi_0=180^\circ$ unless noted.}
\begin{tabular}{lcccccc}
\toprule
Orbit (km) & mean alt. (km) & $\bar i_z$ & $i_0$ & $\bar i$ & $h_{\min}$ & cells \\
\midrule
$60\times300$ & 180 & $76.8^\circ$ & $76^\circ$ & $75.4^\circ$ & 19.8 & 550 \\
 & &  & $76.5^\circ$ & $75.9^\circ$ & 26.3 & 550 \\
 & &  & $76.5^\circ$ ($\psi_0=0^\circ$) & $75.9^\circ$ & 30.6 & 550 \\
 & &  & $77^\circ$ & $76.4^\circ$ & 32.5 & 550 \\
 & &  & $77^\circ$ ($\psi_0=0^\circ$) & $76.4^\circ$ & 35.3 & 550 \\
$60\times350$ & 205 & $77.3^\circ$ & $76.5^\circ$ & $75.9^\circ$ & 18.1 & 550 \\
 & &  & $76.5^\circ$ ($\psi_0=0^\circ$) & $75.9^\circ$ & 23.1 & 550 \\
 & &  & $77.25^\circ$ & $76.6^\circ$ & 27.2 & 550 \\
 & &  & $77.5^\circ$ & $76.9^\circ$ & 29.7 & 550 \\
$70\times350$ & 210 & $77.4^\circ$ & $76.5^\circ$ & $75.9^\circ$ & 27.9 & 549 \\
 & &  & $77.25^\circ$ & $76.6^\circ$ & 36.2 & 547 \\
\bottomrule
\end{tabular}
\end{table}

\subsection*{S6\quad Gravity field and truncation of the zero line}
Because Eq.~\eqref{eq:pred_zero} involves only the odd zonal coefficients, its sensitivity to the gravity model can be checked directly. With GRGM1200A in place of LP165P, the zeros move by at most $0.11^\circ$ between mean altitudes of 50 and 260~km. At 130~km they are $76.42^\circ$ and $84.49^\circ$, the values found numerically with the reduced model in Section~\ref{sec:incl_ec}. The merger moves from 265.8 to 265.1~km. Truncating GRGM1200A at different degrees shows the same convergence as the frozen center in the previous study. At a mean altitude of 130~km the zeros are $74.2^\circ$ and $81.8^\circ$ at degree~15, $76.31^\circ$ and $84.56^\circ$ at degree~40, and $76.40^\circ$ and $84.49^\circ$ from degree~70 to~100. Degree~50 is within $0.02^\circ$ of the converged values at 130 and 230~km, but at a mean altitude of 50~km the low zero still moves by $0.23^\circ$ between degrees 50 and~70. Fields of degree~50 are therefore sufficient for the orbits considered here, and lower orbits need higher degrees.

\subsection*{S7\quad Forced-eccentricity amplitude}
Table~S6 lists the amplitude used for the screening estimates of Section~\ref{sec:pred_bounds} of the main text. It falls with altitude and toward high inclination; for the nominal orbit the value with tesseral terms of degree~50 differs by 0.2~km from that of degree~20.
\begin{table}[htbp]
\centering
\small
\caption*{Table S6\quad Forced-eccentricity amplitude $\bar aA$ (km) of the tesseral terms of degree $\le20$ against the mean altitude $\bar h$ and the inclination; largest value over $\bar e_0\in\{0.02,0.05\}$ and $\psi_0\in\{0^\circ,90^\circ\}$, which change it by at most 1.4~km.}
\begin{tabular}{lccccccc}
\toprule
$\bar h$ (km) & $74^\circ$ & $76^\circ$ & $78^\circ$ & $80^\circ$ & $82^\circ$ & $84^\circ$ & $86^\circ$ \\
\midrule
105 & 29.3 & 29.7 & 29.3 & 28.5 & 26.3 & 23.3 & 19.3 \\
130 & 27.2 & 27.5 & 27.2 & 26.2 & 24.2 & 21.5 & 17.8 \\
155 & 25.3 & 25.6 & 25.2 & 24.2 & 22.4 & 19.8 & 16.6 \\
180 & 23.6 & 23.8 & 23.4 & 22.4 & 20.7 & 18.3 & 15.5 \\
205 & 22.1 & 22.2 & 21.8 & 20.9 & 19.3 & 17.0 & 14.6 \\
230 & 20.7 & 20.8 & 20.4 & 19.4 & 17.9 & 15.9 & 13.6 \\
\bottomrule
\end{tabular}
\end{table}

\subsection*{S8\quad Uncertainty and source of the second-order shift}
This section supplements Section~\ref{sec:pred_exact} of the main text.

\subsubsection*{Uncertainty}
W1 and the $78^\circ$ orbit were used to identify the missing term and are not independent checks. We therefore propagated ten further orbits with the reduced model, at mean altitudes of 105--230~km and mean inclinations of $73.4^\circ$--$83.6^\circ$ ($55\times155$, $85\times225$, $110\times250$, $135\times275$ and $160\times300$~km, two inclinations each, $\psi_0=0^\circ$ or $180^\circ$), and fitted the center of the filtered slow vector over three lunar years. Nine of them circulate; the tenth ($55\times155$~km at $80.5^\circ$) librates and gives no center. For the eight at $\bar i\le82^\circ$ the second-order center agrees with the propagated one within $-0.0009$ to $+0.0006$ in $\eta$, and within $-0.0009$ to $+0.0010$ with W1 and the $78^\circ$ orbit included; the first-order center is off by 0.0019--0.0063. The eight new circulating orbits below $82^\circ$, all inserted at $\psi_0=0^\circ$ or $180^\circ$, cover mean altitudes of 105, 180~km (one each), 155, 205 and 230~km (two each); their rms error is 0.0006, and 0.0007 with W1 ($\psi_0=180^\circ$) and the $78^\circ$ orbit ($\psi_0=90^\circ$) added. On the high branch ($110\times250$~km at $\bar i=83.6^\circ$) the error is $+0.0022$, which we attribute to the drift of the lunar equator (Section~\ref{sec:lon_trade}). We take 0.0013, about twice these rms values, as an empirical error scale, not a confidence bound, for circulating orbits below $82^\circ$, mainly inserted at $\psi_0=0^\circ$ or $180^\circ$; the sample is small, and at 180 and 230~km it rests on one and two orbits. At $\psi_0=90^\circ$ and $270^\circ$, $1^\circ$--$5^\circ$ above the zero line, larger center errors occur (0.0012--0.0025, Section~\ref{sec:valid_cov}), although there the contour, not the center, limits the lowest-altitude prediction; near the line the locked runs at these phases show smaller errors (up to $+2.4$~km in the belt minimum, Table~\ref{tab:lock2}). Near the low zero $\eta_c$ changes by 0.0046 per degree of mean inclination at a mean altitude of 130~km, 0.0033 at 180~km and 0.0025 at 230~km, so the uncertainty of the effective zero line is about $0.3^\circ$ at 130~km, $0.4^\circ$ at 180~km and $0.5^\circ$ at 230~km (Table~\ref{tab:zero2}). The terms of third order, which we have not computed, are contained in this residual.

The drift of the lunar equator is the largest omitted effect on the low branch too: over the mission the inclination of W1 to the equator of date, averaged over a month, varies within $75.7^\circ$--$76.1^\circ$. To measure its effect on the window, the $60\times200$~km orbit was propagated at its two edges ($i_0=76.8^\circ$ and $75.9^\circ$, $\psi_0=180^\circ$) with the lunar spin axis frozen at the epoch, which is the assumption of the theory, and with the moving axis. The drift changes the lowest altitude by 2.2--2.8~km and the count at the upper edge by one cell (329 with the moving axis, 330 with the frozen one), which corresponds to about $0.2^\circ$ in the edges, within the uncertainty above.

\subsubsection*{Source and size of the shift}
Repeating the computation with parts of the field removed identifies the source. For four $60\times200$~km orbits (Table~S8), the shift along $\eta$ is $+0.0022$ to $+0.0058$ with the full field, $+0.0020$ to $+0.0061$ with the tesseral harmonics of order $m\le2$, at most $0.00064$ with those of order $m\le1$, and below $10^{-4}$ with $C_{22}$ and $S_{22}$ alone. The shift is therefore produced by the order-2 tesseral harmonics of all retained degrees acting together, not by $C_{22}$; a closed form would be a double sum over the degrees of these terms, and we tabulate the shift instead (Table~S7). It is positive below about $83^\circ$, where it raises $\eta_c$, falls with altitude from about 0.0068 to about 0.003 between mean altitudes of 105 and 230~km near $76^\circ$--$78^\circ$, and depends little on the insertion phase (0.1--$0.3\times10^{-3}$ between $\psi_0=0^\circ$ and $90^\circ$). Like the forced amplitude of Section~\ref{sec:pred_bounds}, the table is computed from the theory alone and closes the screening without per-orbit propagation.
\begin{table}[htbp]
\centering
\small
\caption*{Table S7\quad Second-order shift of the frozen center along $\eta$, $10^3\,\delta\eta_2$ (Eq.~\ref{eq:exact_dc}), against the mean altitude $\bar h$ and the mean inclination $\bar i$, the $\eta$ component of $\delta\boldsymbol c^{(2)}$ of Eq.~\eqref{eq:exact_dc}, evaluated at the first-order frozen center with $\bar i$ and the insertion phase $\psi_0=0^\circ$ held fixed. At $\psi_0=90^\circ$ the values are lower by 0.1--0.3.}
\begin{tabular}{lccccccc}
\toprule
$\bar h$ (km) & $74^\circ$ & $76^\circ$ & $78^\circ$ & $80^\circ$ & $82^\circ$ & $84^\circ$ & $86^\circ$ \\
\midrule
105 & 6.37 & 6.75 & 6.85 & 4.84 & 1.47 & $-1.08$ & $-2.34$ \\
130 & 5.53 & 5.84 & 5.51 & 3.79 & 1.34 & $-0.62$ & $-1.56$ \\
155 & 4.81 & 5.02 & 4.54 & 3.12 & 1.25 & $-0.28$ & $-1.02$ \\
180 & 4.21 & 4.31 & 3.81 & 2.64 & 1.17 & $-0.04$ & $-0.65$ \\
205 & 3.69 & 3.72 & 3.23 & 2.27 & 1.10 & 0.12 & $-0.38$ \\
230 & 3.25 & 3.22 & 2.78 & 1.97 & 1.03 & 0.24 & $-0.19$ \\
\bottomrule
\end{tabular}
\end{table}
\begin{table}[htbp]
\centering
\small
\caption*{Table S8\quad Shift of the frozen center along $\eta$ ($10^3\,\delta\eta_2$) with parts of the tesseral field: all terms, orders $m\le2$, orders $m\le1$, and $C_{22}$, $S_{22}$ alone ($60\times200$~km orbits).}
\begin{tabular}{lcccc}
\toprule
Orbit & all & $m\le2$ & $m\le1$ & $C_{22}$ only \\
\midrule
$i_0=76.5^\circ$, $\psi_0=180^\circ$ (W1) & 5.83 & 6.07 & 0.17 & $-0.01$ \\
$i_0=78^\circ$, $\psi_0=90^\circ$ & 4.85 & 4.87 & 0.49 & 0.07 \\
$i_0=80.5^\circ$, $\psi_0=0^\circ$ & 3.54 & 3.48 & 0.64 & 0.08 \\
$i_0=80.5^\circ$, $\psi_0=90^\circ$ & 2.22 & 2.04 & 0.56 & 0.06 \\
\bottomrule
\end{tabular}
\end{table}

\subsection*{S9\quad Blind test: predictions and results}
Table~S9 lists the predictions and results of the blind test of Section~\ref{sec:pred_blind} of the main text.
\begin{table}[htbp]
\centering
\scriptsize\setlength{\tabcolsep}{2.5pt}
\caption*{Table S9\quad Blind test: first-order closed-form predictions, recorded before propagation, against the reduced model and GMAT (force model of Section~\ref{sec:sims}). $h_{\min}$: lower bound (Eq.~\ref{eq:pred_low}) and propagated values; cells: upper bound, locked point estimate (est.; all eight values are in the locked prediction file, Data availability) and propagated counts; $\nu T$ and the GMAT $|\Delta\bar\omega|$ (deg). Rows marked $^\dagger$ are off-zero-line controls.}
\resizebox{\linewidth}{!}{%
\begin{tabular}{llccccccccc}
\toprule
Shell (km) & Orbit & \multicolumn{3}{c}{$h_{\min}$ (km)} & \multicolumn{4}{c}{Cells} & $\nu T$ & $|\Delta\bar\omega|$ \\
 & & bound & model & GMAT & bound & est. & model & GMAT & & GMAT \\
\midrule
80--250 & $90\times250$, $76.68^\circ$, $\psi_0=0^\circ$ & 59.2 & 67.7 & 67.3 & 374 & 374 & 374 & 374/374 & 359 & 343 \\
80--250 & $90\times250$, $76.68^\circ$, $\psi_0=180^\circ$ & 59.2 & 64.5 & 64.2 & 374 & 374 & 374 & 374/374 & 359 & 358 \\
100--300 & $110\times300$, $77.28^\circ$, $\psi_0=0^\circ$ & 76.5 & 84.9 & 84.6 & 440 & 440 & 440 & 440/440 & 353 & 334 \\
100--300 & $110\times300$, $77.28^\circ$, $\psi_0=180^\circ$ & 76.5 & 82.1 & 81.9 & 440 & 440 & 440 & 440/440 & 353 & 349 \\
150--350 & $160\times350$, $79.05^\circ$, $\psi_0=0^\circ$ & 125.7 & 133.0 & 132.6 & 440 & 440 & 440 & 440/440 & 351 & 330 \\
150--350 & $160\times350$, $79.05^\circ$, $\psi_0=180^\circ$ & 125.7 & 130.7 & 130.4 & 440 & 440 & 440 & 440/440 & 351 & 346 \\
80--250$^\dagger$ & $90\times250$, $80.5^\circ$, $\psi_0=0^\circ$ & 67.3 & 81.4 & 80.9 & 362 & 345 & 329 & 333/374 & 413 & 368 \\
100--300$^\dagger$ & $110\times300$, $80.5^\circ$, $\psi_0=0^\circ$ & 86.1 & 97.2 & 97.0 & 440 & 435 & 427 & 427/440 & 394 & 364 \\
\bottomrule
\end{tabular}}
\end{table}

\subsection*{S10\quad Further analyses of the longitude study and the epoch}
This section supplements Sections~\ref{sec:lon_trade} and~\ref{sec:discussion} of the main text.

\subsubsection*{Hemispheric pattern of the high-branch designs}
The hemispheric pattern of the high-branch designs (a) and (b) of Section~\ref{sec:lon_trade} is not that of the circular-contour estimate: at $20^\circ$--$45^\circ$ the south is lower by about 6~km in the model, and by 3.9--9.0~km in the 30-s GMAT trajectory of (a), whereas $0.55\times2\bar a\eta_c(\bar i)$ predicts the north lower by about 11~km. The center-corrected contour with the forced term of Section~\ref{sec:pred_exact}, which reproduces the coverage (330 cells) and the lowest altitude of design (b) (34.6~km, against 36.5~km in the model and 35.1~km in GMAT), also gives the north lower, by 2.1--5.1~km. The cause is the motion of the lunar equator. In a single-averaged run of (b) with the zonal harmonics only, no Earth and no forced term, the south is lower by 3.3--8.1~km at $20^\circ$--$45^\circ$, as in the full model; without the tesseral harmonics there is no $\cos2\psi_0$ shift, and the mean inclination of this run is $84.25^\circ$, $0.2^\circ$ below the first-order zero, rather than $83.8^\circ$. With the spin axis of the Moon frozen at the epoch, the same run gives the north lower by 2.5--5.8~km, and the doubly averaged zonal contour, which refers to the equator of the epoch, gives the same values to 0.1~km. The doubly averaged problem and the single-averaged model therefore agree when they refer to the same equator; the reversal comes from the drift of the lunar equator by about $1.5^\circ$ over the mission, which changes the inclination to the equator of date: averaged over a month, it rises from $84.3^\circ$ to $85.3^\circ$ for this run and from $83.8^\circ$ to $84.7^\circ$ in the full model of (b), in both across the high-inclination zero at $84.46^\circ$. W1 lies even closer to its zero ($0.4^\circ$ below the first-order zero), but its inclination to the equator of date stays within $75.7^\circ$--$76.1^\circ$; it is the size of the drift, not the distance from the zero, that differs between the branches. On the high branch, where the design lies within $0.7^\circ$ of the first-order zero, this drift is enough to reverse the hemispheric pattern. The averaged theory of Section~\ref{sec:pred} refers to a fixed equator and does not contain this effect; it predicts the coverage and the lowest altitude of the high-branch designs, but not which hemisphere is crossed lower.

\subsubsection*{Inclination sensitivity of the three designs}
In the model, design (b) keeps the floor over $\pm0.25^\circ$ (30.7--41.2~km). The GMAT sensitivity runs (Table~\ref{tab:lon}) show that increasing the initial inclination by $0.25^\circ$ lowers the minimum altitude to 24.7~km for design (a) and 29.6~km for design (b), below the 30-km floor in both cases, while decreasing it by $0.25^\circ$ raises it to 34.7 and 39.4~km; W1 keeps 34.3--41.3~km in GMAT (34.5--41.3~km in the model). These discrete perturbations do not determine the threshold inclination or establish a navigation tolerance. On the high branch the model overestimates these lowest altitudes by 1.1--2.1~km, and for W1 by at most 0.2~km. All six perturbed orbits still cross the 330 latitude--altitude cells in GMAT; the three-dimensional coverage rises with the inclination on the high branch (97.8\% to 99.9\% for (a), 96.9\% to 99.6\% for (b)) and falls with it for W1 (93.8\% to 89.1\%).

\subsubsection*{Dependence on the epoch}
To test the dependence on the epoch, the recommended orbit was propagated with the reduced model from an epoch three years earlier (2040). It crosses 330 and 328 cells at $\psi_0=180^\circ$ and $0^\circ$, with lowest altitudes of 35.1 and 40.7~km, against 330 and 329 cells and 37.7 and 41.3~km in 2043, and stays above the first-order screening estimate of 32.3~km. The net rotation, however, changes with the epoch: in 2040 the phase $\psi_0=0^\circ$ completes the circulation ($-370^\circ$) and $180^\circ$ falls short ($-356^\circ$), the reverse of 2043. The coverage and the margin are therefore robust to the epoch, but the preferred insertion phase is not and must be chosen for the actual arrival date.

\subsection*{S11\quad Nomenclature}
{\small\setlength{\LTpre}{2pt}\setlength{\LTpost}{6pt}
\begin{longtable}{@{}P{.27\linewidth}P{.70\linewidth}@{}}
\multicolumn{2}{@{}l}{\textit{Coordinate systems and angles}}\\[1pt]
$\mathcal E$, $\mathcal M$ & lunar equator of date and DE405 principal-axis (Moon-fixed) system, as in the previous study \\
$\hat{\mathbf I},\hat{\mathbf J},\hat{\mathbf K}$ & unit vectors of $\mathcal E$: ascending node of the equator of date on the J2000 lunar equator, $\hat{\mathbf K}\times\hat{\mathbf I}$, lunar spin axis of date \\
$\hat{\mathbf i},\hat{\mathbf j},\hat{\mathbf k}$ & unit vectors of $\mathcal M$ (principal axes of least, intermediate and greatest moment of inertia) \\
$\theta$ & rotation angle of $\hat{\mathbf i}$, measured from $\hat{\mathbf I}$, deg \\
\multicolumn{2}{@{}l}{\textit{Orbit and design variables}}\\[1pt]
$a,e,i$ & osculating semimajor axis (km), eccentricity and inclination (deg, to the equator of date); a bar denotes the mean value and a subscript 0 the value at the epoch \\
$i_0$ & initial (design) inclination, deg \\
$\bar i$ & mean inclination, Eq.~\eqref{eq:ibar}; second-order mean elements, Section~\ref{sec:pred_exact} \\
$\Omega,\omega,f,u$ & node, argument of perilune, true anomaly, argument of latitude, deg \\
$n$, $n_E$ & mean motion of the orbit and of the Earth about the Moon \\
mean elements & elements with the short-period (orbital) and monthly (tesseral, forced) oscillations removed; overbars denote mean quantities \\
$\bar h_p,\bar h_a$ & mean perilune and apolune altitudes, $\bar a(1\mp\bar e)-R_M$, km \\
$\bar h$ & mean altitude $(\bar h_p+\bar h_a)/2=\bar a-R_M$, km; not the time average of the altitude, nor the mean of the actual lowest and highest altitudes \\
$\psi_0$ & insertion phase $\Omega_0-\theta_0$, deg \\
$\bar\omega_0$ & initial mean argument of perilune ($90^\circ$) \\
$\bar e_0$ & mean (targeted) initial eccentricity $(\bar h_a-\bar h_p)/(2\bar a)$ \\
$\bar i_z(\bar a)$ & low-inclination zero of $\eta_c$ in mean inclination at mean semimajor axis $\bar a$ \\
$T$ & mission duration (1063~days) \\
\multicolumn{2}{@{}l}{\textit{Slow motion and closed form}}\\[1pt]
$\bar\varepsilon=\xi+\mathrm i\eta$ & slow eccentricity vector $\bar e\,\mathrm e^{\mathrm i\bar\omega}$ \\
$\varepsilon_c$, $\eta_c$ & frozen center and its signed coordinate along $\bar\omega=90^\circ$ \\
$\rho$ & semi-axis of the slow contour along $\eta$, $|\bar e_0-\eta_c|$ \\
$\kappa$, $\nu$ & axis ratio and rotation rate of the slow contour, Eq.~\eqref{eq:pred_ec} \\
$\Delta\bar\omega$ & net rotation of the slow periapsis over the mission, deg \\
$K$, $K_0$ & doubly averaged potential and its $\bar e^0$ part \\
$c_1,c_2,c_3$ & coefficients of the quadratic-in-$\bar e$ expansion, Eq.~\eqref{eq:pred_c} \\
$E_l,T_l,W_l$ & inclination functions, Eq.~\eqref{eq:pred_incfun} \\
$H$ & $\sqrt{1-\bar e^2}\cos \bar i$ \\
$A$ & amplitude of the monthly forced eccentricity (dimensionless; $\bar aA$ in km) \\
$\iota_E$ & tilt of the Earth's orbit to the lunar equator, Eq.~\eqref{eq:exact_RE} \\
$J$, $\bar\omega_J$ & inclination to the Earth's orbit plane and argument of perilune from the mutual node \\
$\mathsf M$ & Jacobian of the first-order slow equations in $(\xi,\eta)$, Eq.~\eqref{eq:exact_dc} \\
$\delta\boldsymbol c^{(2)}$, $\delta\eta_2$ & second-order shift of the frozen center and its $\eta$ component \\
$\boldsymbol c^{(2)}$, $\rho^{(2)}$ & second-order frozen center and radius of the slow contour toward the origin \\
$m_2$ & clearance of the origin by the second-order slow contour, Eq.~\eqref{eq:exact_m} \\
$r(u)$ & half-width of the altitude band at argument of latitude $u$, Eq.~\eqref{eq:pred_band} \\
$\bar e^{\rm ell}_{\max}$ & largest eccentricity on the slow ellipse \\
\multicolumn{2}{@{}l}{\textit{Gravity field}}\\[1pt]
$\mu$, $R_M$ & gravitational parameter of the Moon and reference radius of the gravity field (1738.0~km) \\
$J_l$, $P_l$, $P_l^m$ & zonal coefficient, Legendre polynomial and associated Legendre function \\
$\bar R_Z$, $\bar R_E$ & doubly averaged zonal and Earth disturbing functions \\
\multicolumn{2}{@{}l}{\textit{Coverage}}\\[1pt]
$h$, $\varphi$ & altitude above $R_M$ (km; presented values above $R_{\rm alt}$) and latitude (deg) \\
$h_{\rm alt}$ & presented altitude, above $R_{\rm alt}$ (km); $h+R_M=h_{\rm alt}+R_{\rm alt}$ \\
$R_{\rm alt}$ & radius of the altitude reference sphere, the lunar radius of GMAT (1738.2~km) \\
$[h_1,h_2]$ & altitude shell, km \\
$h_f$ & safety floor on the lowest altitude (30~km) \\
$h_{\min}$ & lowest altitude over the mission (per-revolution minimum, at any latitude), km \\
$h_{\rm belt}$, $\hat h_{\rm belt}$ & lowest crossing altitude in the latitude belt, propagated and predicted, km \\
$\delta_{\rm bg}$ & belt-to-global discrepancy $h_{\rm belt}-h_{\min}$, km \\
$\Delta h$ & altitude bin width (here 10~km) \\
$\Delta\varphi$, $\Delta\lambda$ & latitude spacing and longitude bin of the cells (here $5^\circ$, $10^\circ$) \\
$N_c$ & number of latitude--altitude cells of a shell, Eq.~\eqref{eq:nc} \\
$N_{\rm cov}$ & number of covered cells (crossed at least once) \\
$C$, $C^*$ & coverage, Eq.~\eqref{eq:cov}, and best coverage in the design set, Eq.~\eqref{eq:cstar} \\
$\varphi_{\min}$, $\varphi_{\max}$ & limits of the latitude belt (here $20^\circ$, $70^\circ$) \\
$L(\lambda)$, $R$ & lowest crossing altitude in longitude bin $\lambda$ and its range over longitude, km \\
$D$ & near/far offset of the lowest crossing altitude, km \\
\end{longtable}}

\end{document}